\documentclass[twocolumn,superscriptaddress]{revtex4}
\usepackage{doi}
\usepackage{hyperref}
\usepackage{url}
\hypersetup{
  colorlinks=true,        
  linkcolor=blue,         
  citecolor=cyan,         
}

\usepackage{graphicx}
\usepackage{dcolumn}
\usepackage{bm}
\usepackage{color}
\usepackage{enumitem}
\usepackage{amsmath}
\usepackage{amssymb}
\usepackage{soul}
\usepackage{xcolor}

\begin{document}

\title{Energy extraction from a rotating Ho\v{r}ava black hole through the repetitive Penrose process}

\author{Mirzabek Alloqulov}
\email{malloqulov@gmail.com}\thanks{Corresponding author}
\affiliation{School of Physics, Harbin Institute of Technology, Harbin 150001, People’s Republic of China}

\affiliation{University of Tashkent for Applied Sciences, Str. Gavhar 1, Tashkent 100149, Uzbekistan}

\affiliation{Department of Physics, New Uzbekistan University, Movarounnahr str. 1, Tashkent 100000, Uzbekistan}

\affiliation{Tashkent State Technical University, Tashkent 100095, Uzbekistan}

\author{Bobomurat Ahmedov}
\email{ahmedov@astrin.uz}\thanks{Co-corresponding author}

\affiliation{School of Physics, Harbin Institute of Technology, Harbin 150001, People’s Republic of China}
\affiliation{Institute for Advanced Studies, New Uzbekistan University, Movarounnahr str. 1, Tashkent 100000, Uzbekistan}

\affiliation{Institute of Theoretical Physics, National University of Uzbekistan, Tashkent 100174, Uzbekistan}

\author{Chengxun Yuan}
\email{yuancx@hit.edu.cn}\thanks{Co-corresponding author}

\affiliation{School of Physics, Harbin Institute of Technology, Harbin 150001, People’s Republic of China}

%
\date{\today}
\begin{abstract}
This paper is devoted to the investigation of the repetitive Penrose process around a rotating Ho\v{r}ava black hole (BH). We begin with a brief overview of the spacetime geometry, focusing on its horizon and ergoregion structures. Although the event horizon remains unchanged with respect to the Lorentz-violating parameter $\eta$, the outer boundary of the ergoregion is modified, affecting the region available for energy extraction. 
We then examine the repetitive Penrose process by setting the conservation laws and corresponding iterative stopping conditions. By numerically tracking the evolution of the BH parameters and the energetics of the process, we investigate the influence of the $\eta$ parameter and the particle splitting location on the efficiency and termination of successive extraction cycles. Our results indicate that the process terminates before the complete rotational energy reservoir is exhausted, leaving a significant amount of extractable energy in the BH. 
\end{abstract}

\maketitle

\section{Introduction}

Rotating black holes (BHs) possess a substantial reservoir of energy associated with their angular momentum, which can, in principle, be tapped through suitable mechanisms. One of the earliest theoretical proposals for accessing this reservoir is the Penrose process, in which an incident particle enters the ergoregion and splits into two fragments. Under appropriate kinematic conditions, one fragment acquires negative conserved energy with respect to an observer at infinity and subsequently crosses the event horizon, whereas its companion escapes with an energy exceeding that of the initial particle~\cite{Penrose, Penrose:1969pc}. Consequently, the BH loses mass and angular momentum, allowing rotational energy to be transferred to the escaping fragment. The irreducible mass provides a lower bound on the mass attainable through such extraction processes because the area of the event horizon cannot decrease~\cite{Wald:1974kya, Bardeen:1972fi}. This establishes the ergoregion as a key physical domain for rotational energy extraction. Since its original formulation, the Penrose mechanism and its generalizations have been investigated extensively using different theoretical approaches~\cite{1985ApJ...290...12W, PhysRevD.29.2712, PhysRevD.30.1625, Bhat:1985hpc, Wagh:1989zqa, PhysRevLett.109.121101, Dadhich_2018, shaymatov2024energeticsbuchdahlstarsmagnetic, 1986ApJ...307...38P, Xamidov:2024wou, Shaymatov:2024fle, Schnittman_2018, Viththani:2024map, Patel:2023efv, Zhang:2025blr, Tursunov:2019oiq, Shaymatov22b, Tursunov20ApJ, PhysRevD.104.084099, Alloqulov2023302, Xamidov:2025pln, Alloqulov:2024cto, Kurbonov:2023uyr, Zeldovich1971, PRESS1972, Bekenstein1998, Brito_2020, Khodadi:2021mct, Blas:2022fvy, Yang:2022uze, Jha:2022tdl, Jha:2023htn, Jha:2023jde, Yu:2024mye, Redondo-Yuste:2025ktt}. Complementary routes involving electromagnetic fields and plasma dynamics, including the Blandford-Znajek mechanism and magnetic reconnection, have also been explored as means of extracting energy from rotating BHs~\cite{1977MNRAS.179..433B, Koide:2008xr, Comisso21, Yao:2026cvs, Shaymatov2024, Zeng:2025olq, Long:2024tws, Rodriguez:2024jzw, Zhang:2024rvk, Ye:2023xyv, Li:2023nmy, Wang:2022qmg, Carleo:2022qlv, Cheng:2025qlc}.

While an individual Penrose event can extract rotational energy, its efficiency is restricted by the decay kinematics and the conditions imposed on the fragments inside the ergoregion. This motivates investigating whether multiple successive interactions can increase the total energy extracted from a BH. The possibility of recovering the rotational energy reservoir through repeated extraction events was already discussed by Misner, Thorne and Wheeler~\cite{MTW1973}. A systematic treatment of this idea, however, has emerged only in more recent studies. Building upon the theoretical framework developed by Zhang and Prakapenia~\cite{Zhang2024}, Ruffini \textit{et al.}~\cite{Ruffini:2024dwq, Ruffini:2024irc} demonstrated that the repetitive Penrose process must be treated as a nonlinear sequence, since the BH mass and angular momentum change after every extraction cycle. Although successive interactions progressively reduce the BH spin and increase its irreducible mass, the rotational reservoir cannot be completely exhausted through any finite sequence of physically admissible iterations. Each cycle involves the capture of a negative-energy fragment and the escape of another fragment carrying a net energy gain. The continuation of the process is therefore governed by the changing BH parameters and the kinematic restrictions associated with the particle decay location. The process terminates when the required conditions for another extraction event can no longer be satisfied, before the entire rotational energy reservoir is depleted. This framework has subsequently been investigated in several other BH geometries~\cite{Wang:2025nfv, Zeng:2026egq, Zeng:2026jpn, Alloqulov:2026cyb, Kumar:2026nlm, Alipour:2026qnh, Sabir:2026slv, Wu:2026nyg}. Related extensions have also addressed the repetitive electro-Penrose process~\cite{Hu_2026, alipour2026, Li:2026zgf} and the repetitive magnetic Penrose process~\cite{Wang:2026jah}.

An important question is whether the characteristic properties of repetitive energy extraction remain intact when the underlying gravitational geometry departs from the standard solutions of general relativity (GR). Ho\v{r}ava gravity provides a useful theoretical setting in which to examine this issue. Initially proposed as a candidate for an ultraviolet-complete quantum gravity, the theory incorporates anisotropic scaling between space and time, allowing Lorentz symmetry to be modified at high energies~\cite{Horava2009}. Within its low-energy, non-projectable formulation, deviations from GR arise through the coupling constants associated with the kinetic and spatial curvature contributions to the gravitational action. Departures of these couplings from their relativistic values introduce Lorentz-violating corrections~\cite{Blas:2022fvy}. An exact rotating BH solution in this sector was obtained by Devecio\v{g}lu and Park~\cite{devecioglu2026}, and subsequent investigations have examined its geometric structure and physical implications~\cite{Liu:2025lwj, Zhao:2025nwi, Sui:2026pyf, Zhao:2026wqx, Mehmood:2026fka, Guo:2026gwr, Zhou:2026evp}. For the problem considered here, a particularly relevant feature is that the horizon locations coincide with those of the Kerr solution, leaving the horizon area, the irreducible mass and the extractable energy unchanged. By contrast, the outer edge of the ergoregion is sensitive to the additional spacetime parameters, potentially modifying the conditions under which particle decay and energy extraction can occur.

We investigate the repeated Penrose process around a rotating Ho\v{r}ava black hole (BH). After reviewing the spacetime, we describe the conservation laws for particle decay and identify the conditions required for the process to proceed at each step. The mass deficit must be positive, the captured fragment must have negative energy, the irreducible mass must not decrease, and the extractable energy must remain positive. The turning points must also lie in the appropriate positions relative to the maxima of the effective potential. These conditions yield the minimum spin required for each particle and show that the incoming particle determines when the process terminates. We then follow how the BH mass, spin, and extractable energy change over successive cycles. To assess the influence of $\eta$ and the decay radius, we calculate the cumulative energy extracted and two efficiency metrics: the energy return on investment (EROI) and the energy utilization efficiency (EUE). Using the particle parameters from Ref.~\cite{Ruffini:2024dwq} allows us to compare our results directly with the Kerr case.

The paper is organised as follows. Section~\ref{sec:2} reviews the spacetime and the theoretical framework of the repetitive Penrose process. Section~\ref{sec:conditions} presents the stopping conditions and the analysis of the spin lower limits. We provide numerical results together with their discussions in Section~\ref{sec:numerical}, while Section~\ref{summary} summarizes our main conclusions. Throughout, we use geometric units $G=c=1$.

\section{Spacetime and theoretical framework of repetitive Penrose process}\label{sec:2}

In this section, we provide a brief review of the spacetime of the rotating Ho\v{r}ava BH and the theoretical framework of the repetitive Penrose process. The spacetime metric can be written as~\cite{devecioglu2026} 
\begin{eqnarray}
 ds^2=-N^2dt^2+\frac{\rho^2}{\Delta}dr^2+\rho^2d\theta^2+\frac{\Sigma^2\sin^2{\theta}}{\rho^2}(d\phi+N^{\phi}dt)^2\,,
\end{eqnarray}
where
\begin{eqnarray}
 &&\rho^2=r^2+a^2\cos^2{\theta}\,, \quad \Delta=r^2-2Mr+a^2\,, \nonumber \\
 && \Sigma^2=(r^2+a^2)\rho^2+2Mra^2\sin^2{\theta}\,,
\end{eqnarray}
and 
\begin{align}
    N^2=\frac{\rho^2\Delta}{\Sigma^2}\,, \quad N^{\phi}=-\frac{2aMr\sqrt{\kappa\epsilon}}{\Sigma^2}\,,
\end{align}
where $M$ and $a$ refer to the BH mass and spin, respectively, and the combination $\kappa\epsilon$ denotes the departure from the GR limit. For simplicity, one can introduce a dimensionless Lorentz-violating parameter $\eta$ as follows:
\begin{equation}
    \eta=\sqrt{\kappa\epsilon}-1\,.
\end{equation}
It should be emphasized that the Kerr BH can be recovered when $\eta=0$, and the Schwarzschild BH when $a=0$.
One can find the horizon of the rotating Ho\v{r}ava BH by solving $g^{rr}=0$. It is worth noting that the horizons are the same as those for the Kerr BH, i.e.,
\begin{equation}
 r_{\pm}=M\pm\sqrt{M^2-a^2}\,.
\end{equation}
Furthermore, the surface area of the event horizon can be found as~\cite{Zhang2024}
\begin{equation}
    S=\int_0^{\pi}\int_0^{2\pi} \sqrt{g_{\theta\theta}g_{\phi\phi}} d \phi d\theta=4\pi(r_{+}^2+a^2)\,.
\end{equation}
By utilizing the above expression, one can get the irreducible mass as follows: 
\begin{equation}\label{irreducible}
    M_{irr}=\sqrt{\frac{S}{16\pi}}=\frac{1}{2}\sqrt{r^2_{+}+a^2}\,.
\end{equation}
We can write the extractable energy in the following form~\cite{Ruffini:2024dwq, Ruffini:2024irc}
\begin{equation}
    E_{extractable}=M-M_{irr}=M-\frac{1}{2}\sqrt{r_+^2+a^2}\,.
\end{equation}
Because it shares the same horizon structure as the Kerr BH, the irreducible mass and extractable energy are the same as those of the Kerr BH. For convenience, throughout the manuscript we use BH spin in dimensionless form, i.e., $\hat{a}=a/M$.
\begin{figure}
\centering
    \includegraphics[scale=0.35]{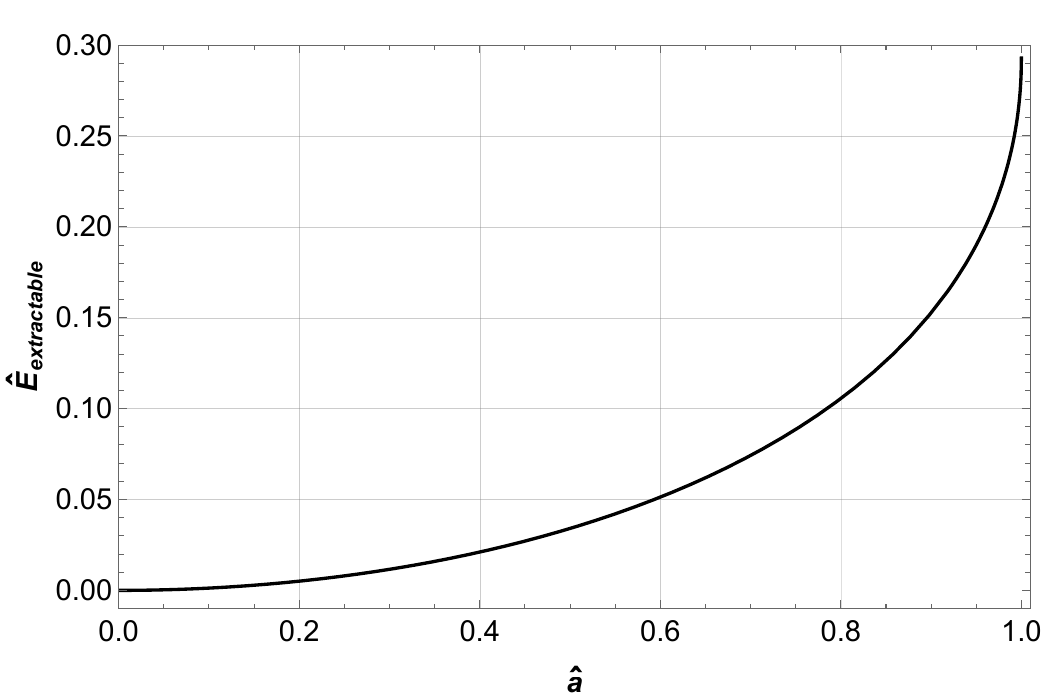}
    \includegraphics[scale=0.35]{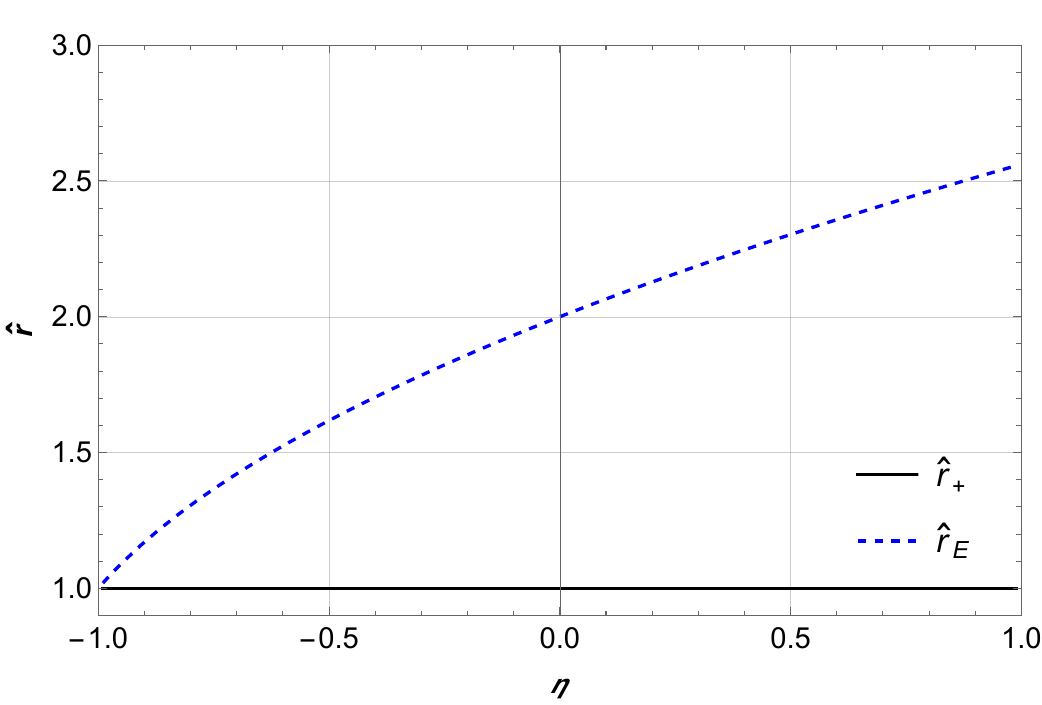}
    \caption{The top panel shows the dimensionless extractable energy as a function of the dimensionless spin. Bottom panel: the plot illustrates the dependence of the event horizon (black solid line) and ergosphere (blue dashed line) radii on the $\eta$ parameter. Here, $\hat{a}=1$ is considered.}
    \label{fig:horizon}
\end{figure}
\begin{figure*}
    \centering
    \includegraphics[scale=0.32]{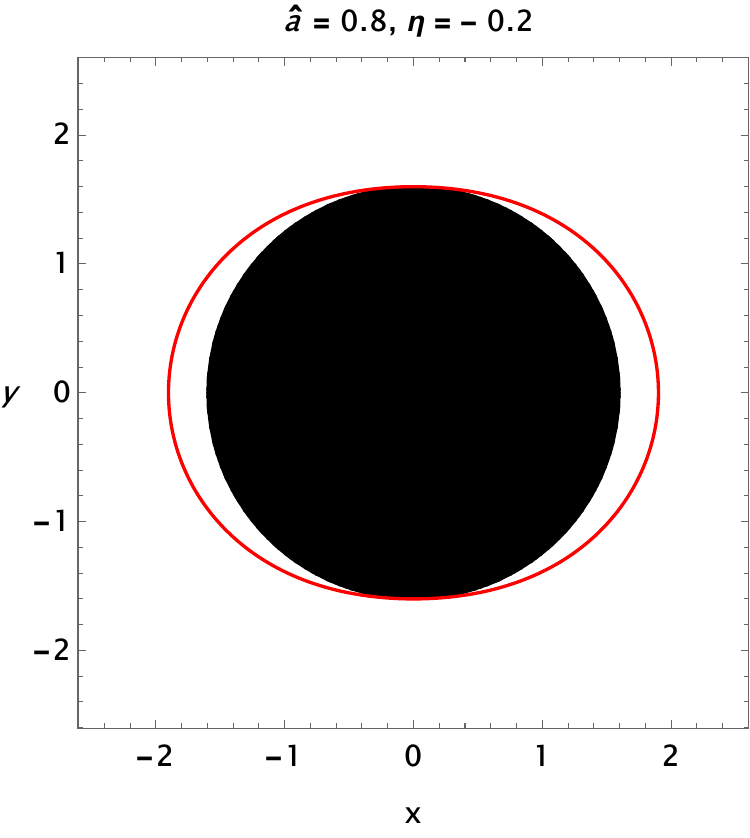}
    \includegraphics[scale=0.32]{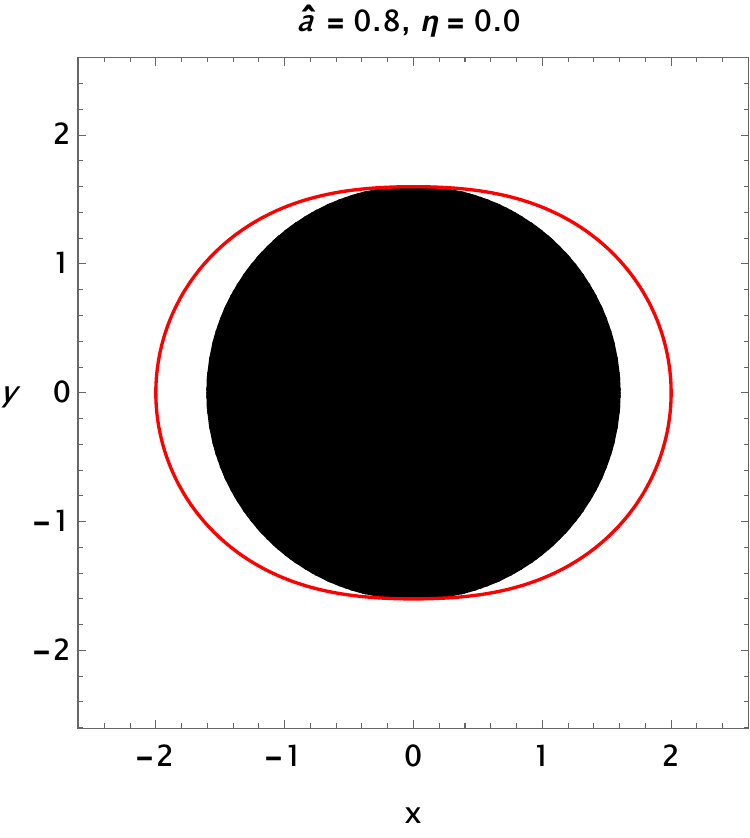}
    \includegraphics[scale=0.32]{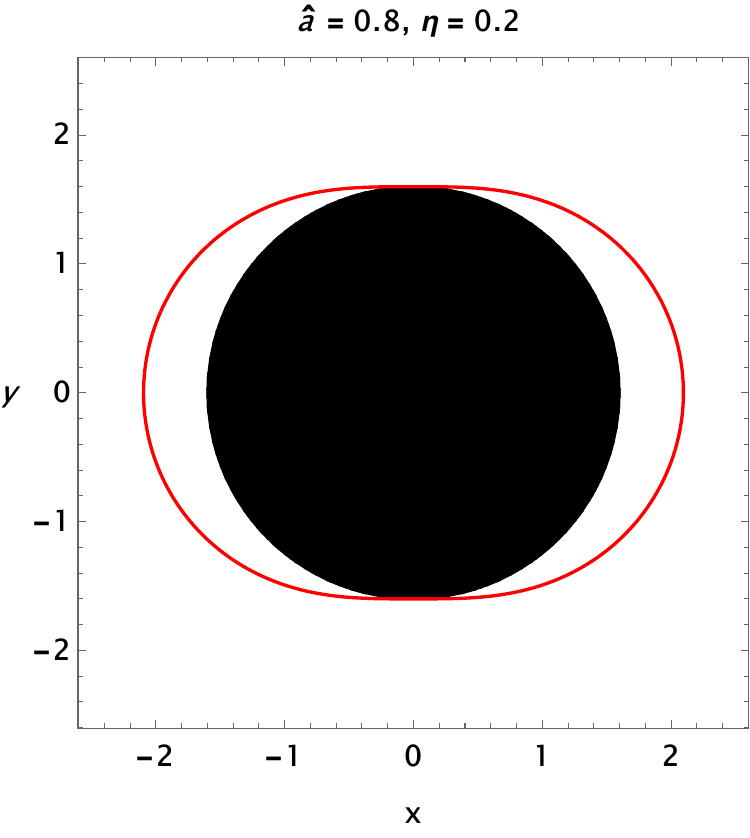}
    \includegraphics[scale=0.32]{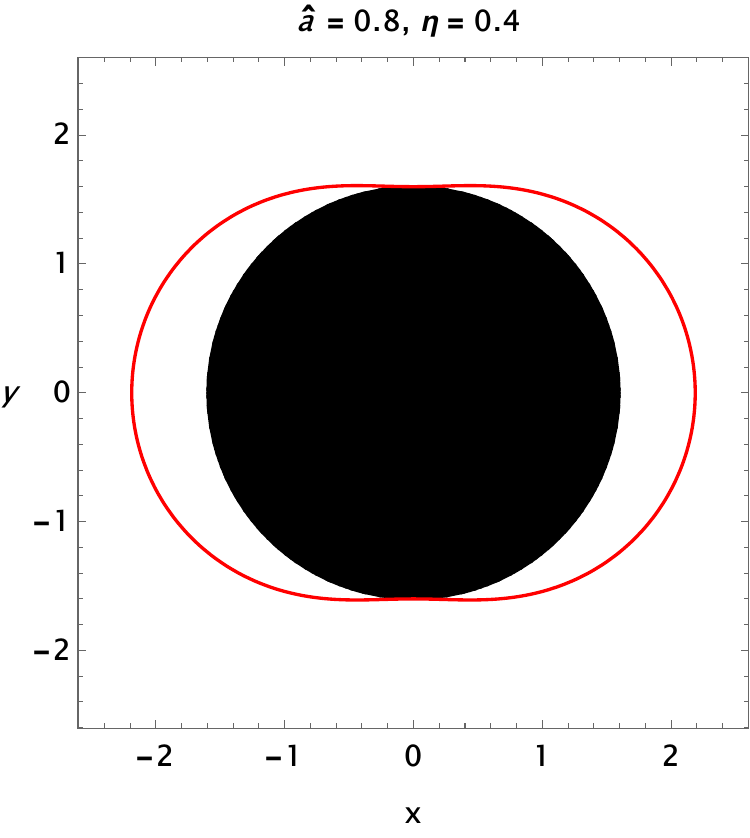}
    \includegraphics[scale=0.32]{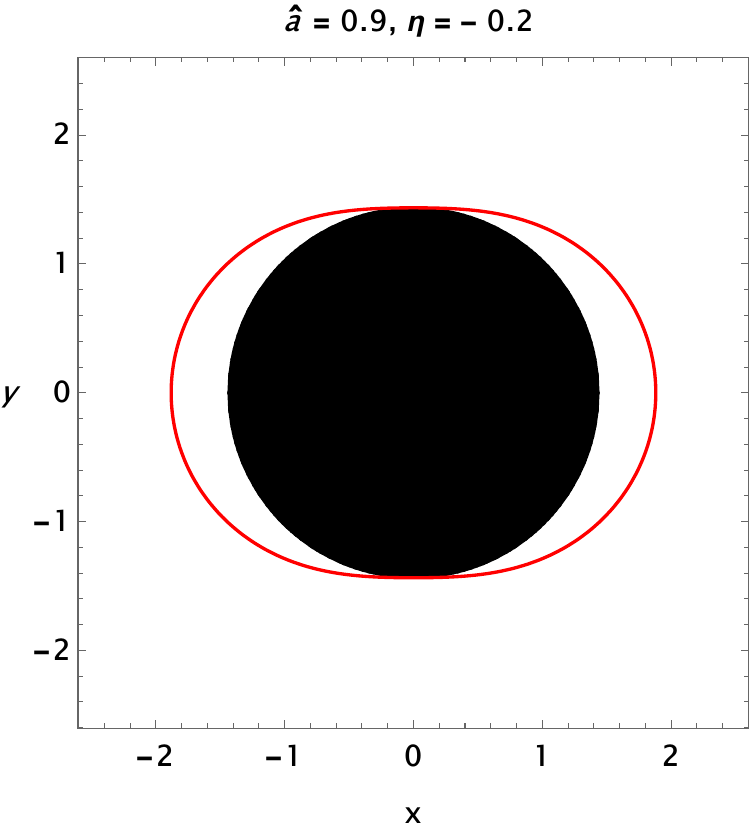}
    \includegraphics[scale=0.32]{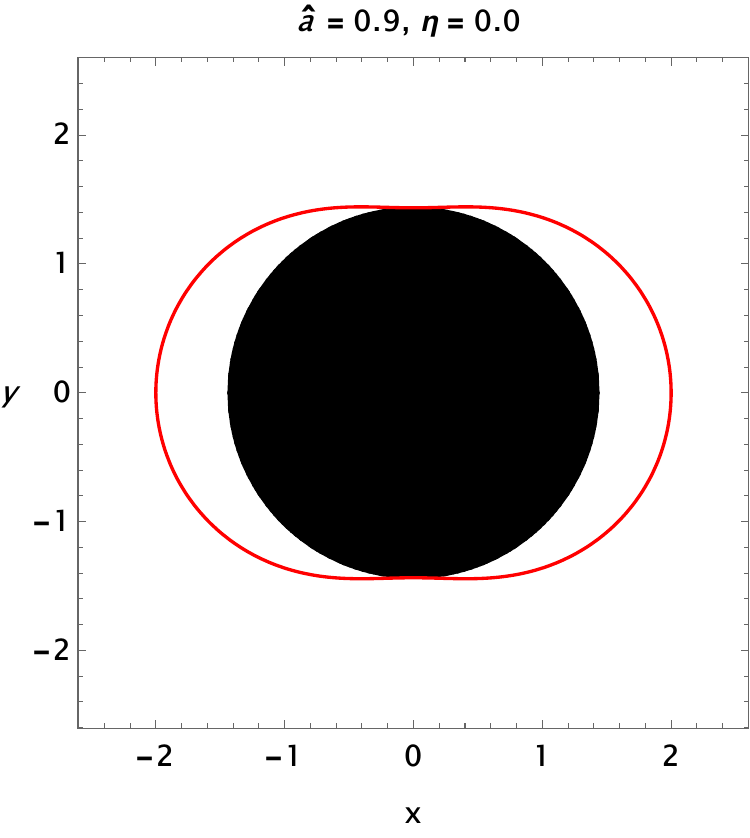}
    \includegraphics[scale=0.32]{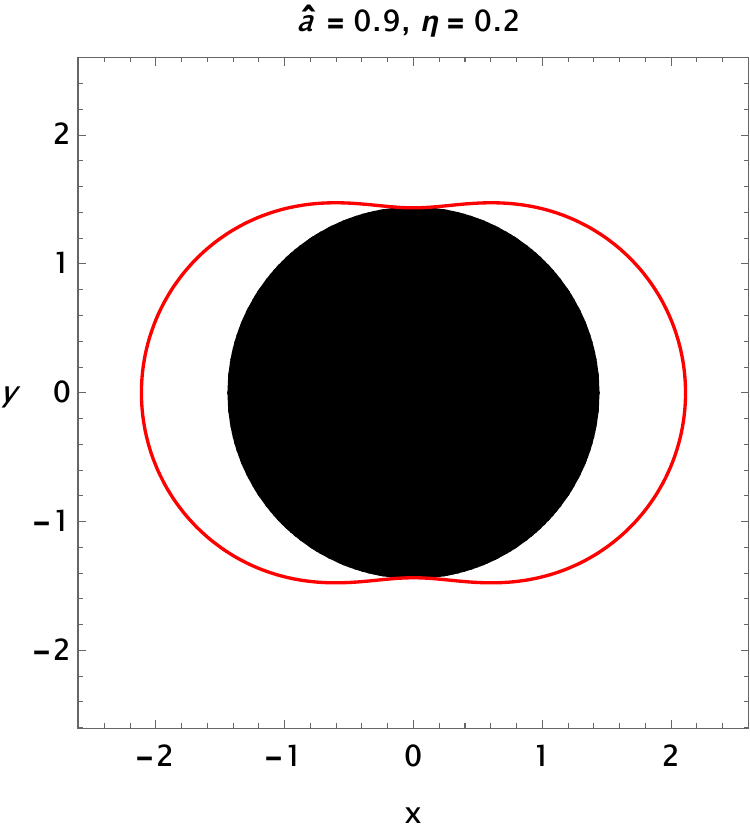}
    \includegraphics[scale=0.32]{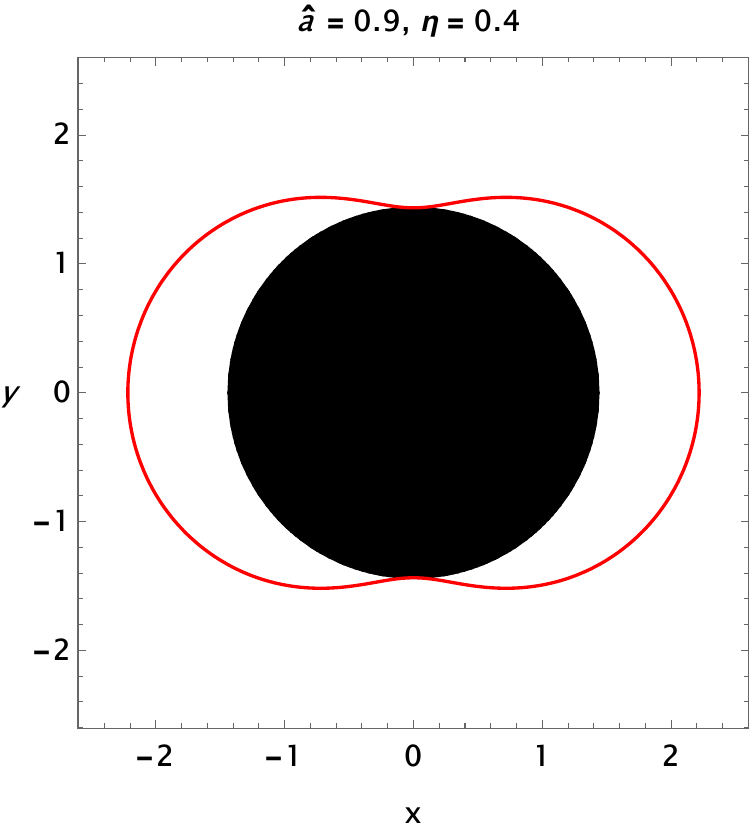}
    \includegraphics[scale=0.32]{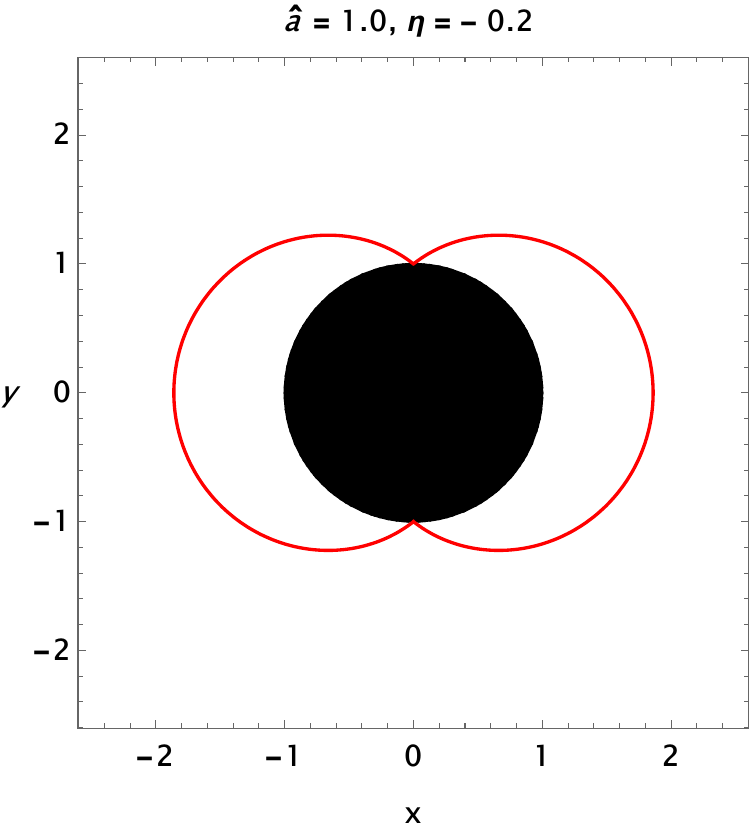}
    \includegraphics[scale=0.32]{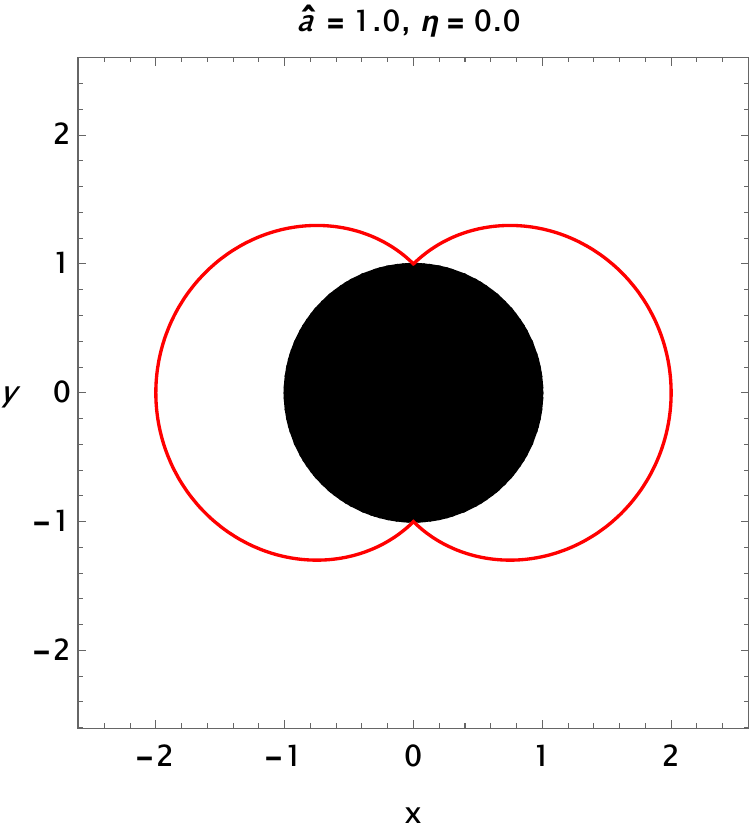}
    \includegraphics[scale=0.32]{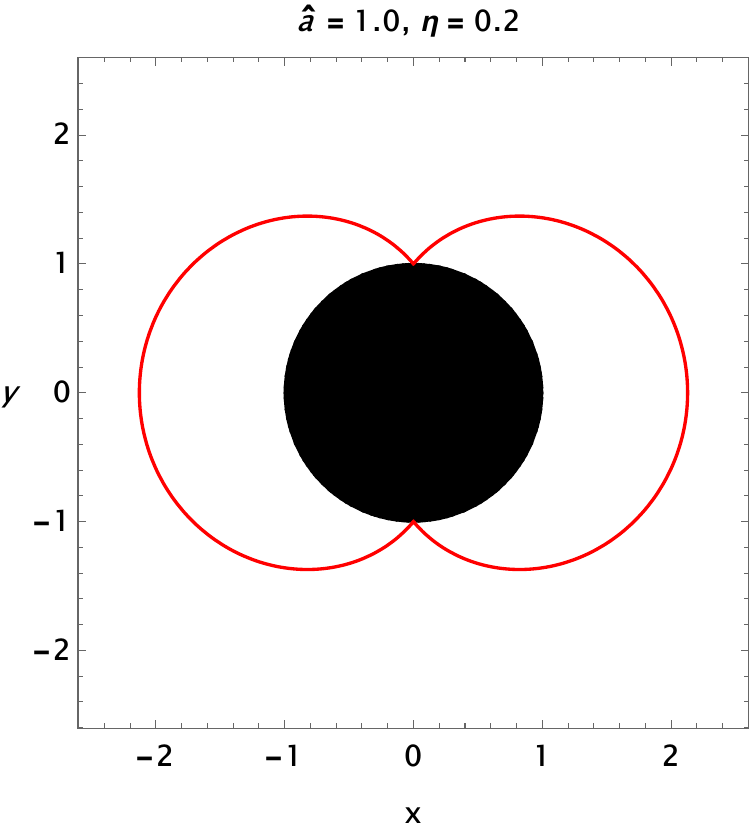}
    \includegraphics[scale=0.32]{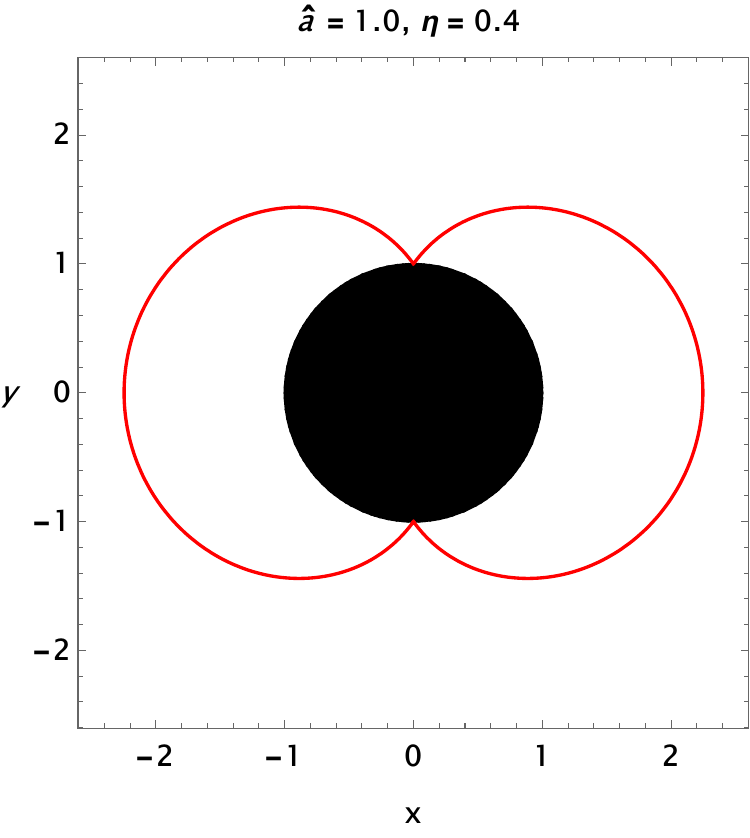}
    \caption{The plot demonstrates the ergoregion configurations for different values of the dimensionless spin parameter $\hat{a}$ and $\eta$ parameter. The rows correspond to $\hat{a}=0.8$, $0.9$ and $1.0$, while the columns represent $\eta=-0.2$, $0.0$, $0.2$ and $0.4$. The black filled regions represent the BHs, while the red curves delineate the outer boundaries of the ergoregions.}
    \label{erg}
\end{figure*}
The left panel of Fig.~\ref{fig:horizon} demonstrates the dependence of the extractable energy on the spin of BH $\hat{a}$. It is evident from this panel that the extractable energy increases with the rise of the BH spin and reaches its maximum at $\hat{a}=1$ with $\hat{E}_{extractable,\max}=1-\frac{1}{\sqrt{2}}$. 
In the right panel of Fig.~\ref{fig:horizon}, we plot the event horizon radius and outer ergoregion surface as a function of the $\eta$ parameter for $\hat{a}=1$. As shown in this figure, the event horizon radius does not depend on the $\eta$ parameter; therefore, it is shown as a black solid horizontal line. In addition, there is an increase in the values of the outer ergoregion surface under the influence of the $\eta$ parameter. To be more informative, we plot the ergoregion configurations  for the different values of the dimensionless spin and $\eta$
parameter in Fig.~\ref{erg}. The black filled regions and red curves, respectively, refer to the BHs and outer boundaries of the ergoregions. 

As described in the previous section, the original Penrose process begins when an incoming particle, labeled particle 0, enters the ergoregion of a rotating BH and breaks into two fragments. The first fragment (particle 1) has negative energy as measured at infinity and falls into the BH, whereas the second fragment (particle 2) escapes to infinity with more energy than the incoming particle had. This mechanism can be extended through what is known as the repetitive Penrose process. In this version, the outgoing particle 2 can undergo additional splittings of the same kind before reaching infinity. Each repetition extracts more rotational energy from the BH, so the cumulative extraction is more efficient than in a single Penrose event. We next examine in detail how energy is extracted from the rotating Ho\v{r}ava BH through the repetitive Penrose process. The conservation laws for energy, angular and radial momenta take the following form\cite{Ruffini:2024dwq, Ruffini:2024irc}:
\begin{eqnarray}
 \hat{E}_0&=&\tilde{\mu}_1\hat{E}_1+\tilde{\mu}_2\hat{E}_2\,, \nonumber \\
 \hat{p}_{\phi 0}&=&\tilde{\mu}_1 \hat{p}_{\phi 1}+\tilde{\mu}_2 \hat{p}_{\phi 2}\,, \qquad
\hat{p}_{r 0}=\tilde{\mu}_1 \hat{p}_{r 1}+\tilde{\mu}_2 \hat{p}_{r 2}\,,   
\end{eqnarray}
with
\begin{align}
\tilde{\mu}_i=\frac{\mu_i}{\mu_0},\,\,\, \hat{E}_i=\frac{E_i}{\mu_i},\,\,\, \hat{p}_{\phi i}=\frac{p_{\phi i}}{\mu_i M}, \,\,\, \hat{p}_{r i}=\frac{p_{r i}}{\mu_i}\,,
\end{align}
where $i$ ranges from 0 to 2 and $\mu_i$ is the mass of the $i$th particle.
In this work, for simplicity, we consider the motion on the equatorial plane, i.e., $\theta=\pi/2$. After that, the effective potential can be obtained by utilizing the equations of motion for a particle moving radially as~\cite{Wang:2025nfv, Zeng:2026egq}
\begin{equation}
\hat{V}_{eff, i}^{\pm}=\frac{g^{t\phi}\hat{p}_{\phi i} \mp \sqrt{(g^{t\phi})^2\hat{p}^2_{\phi i}-g^{tt}(g^{\phi \phi}\hat{p}^2_{\phi i}+1)}}{g^{tt}}\,.
\end{equation}
We consider $\hat{E}_i=\hat{V}_{eff,i}^+$ case for subsequent analysis. This choice ensures that all three particles are at their turning points, so that each particle’s radial momentum is zero at the decay location. This condition simplifies the kinematic relations for the splitting process, making it possible to analyze the energy extraction analytically. Turning points mark the transition between inward and outward radial motion, making them the most favorable locations for particle splitting within the ergoregion. Configurations close to these points are also known to yield the highest efficiency for the Penrose process, making them especially useful for studying repetitive energy extraction from rotating BHs. We additionally adopt the analytic results for $\hat{p}_{\phi 0}$, $\hat{p}_{\phi 2}$, $\hat{E}_1$ and $\hat{E}_2$ presented in Ref.~\cite{Wang:2025nfv}. 
Note that we need to use the following infinitesimal relations when considering the changes in the mass and angular momentum of a rotating BH in the test particle limit:
\begin{align}
    dM=E_1\,, \quad dL=p_{\phi}\,.
\end{align}
In the iterative procedure below, the finite changes are interpreted as discrete realizations of the above differential relations as corresponding to a first-order Euler discretization. Accordingly, at the $n$-th iteration, the remaining mass and angular momentum of the rotating Ho\v{r}ava BH evolve as follows
\begin{eqnarray}\label{iter1}
   M_n&=&M_{n-1}+\Delta M_{n-1}=M_{n-1}+\hat{E}_{1,n-1}\mu_{1,n-1}\,, \nonumber \\
   L_n&=&L_{n-1}+\hat{p}_{\phi 1}\mu_{1,n-1}M_{n-1}\,,
\end{eqnarray}
where $L_0=\hat{a}_0M_0^2$, while the dimensionless spin of the BH $\hat{a}$ updates in the following form
\begin{equation}\label{iter2}
 \Delta \hat{a}_{n-1}=\frac{L_n}{M^2_n}-\frac{L_{n-1}}{M^2_{n-1}}\,.
\end{equation}
Furthermore, the extractable energy changes as~\cite{Wang:2025nfv} 
\begin{equation}
\Delta E_{extractable, n-1}=\Delta M_{n-1}-\Delta M_{irr,n-1}\,.
\end{equation}
The extracted energy via this mechanism can be written as $E_{extracted,n}=M_0-M_n$. The EROI and EUE, $\xi_n$ and $\Xi_n$, characterize the effectiveness of energy extraction. One can write their expressions as~\cite{Wang:2025nfv, Zeng:2026jpn}
\begin{eqnarray}
 \xi_n&=&\frac{E_{extracted,n}}{nE_0}\,, \nonumber \\
 \Xi_n&=&\frac{E_{extracted,n}}{E_{extractable,0}-E_{extractable,n}}\,.
\end{eqnarray}

\section{Iterative stopping conditions}\label{sec:conditions}

\begin{figure*}
    \includegraphics[scale=0.35]{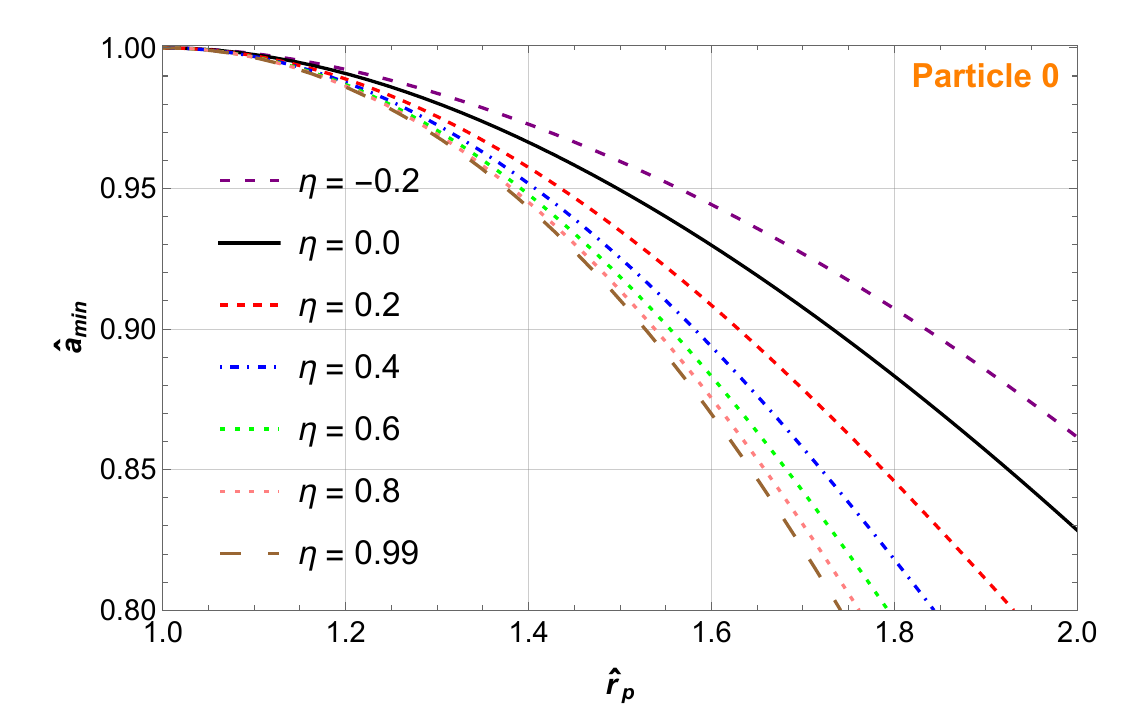}
    \includegraphics[scale=0.35]{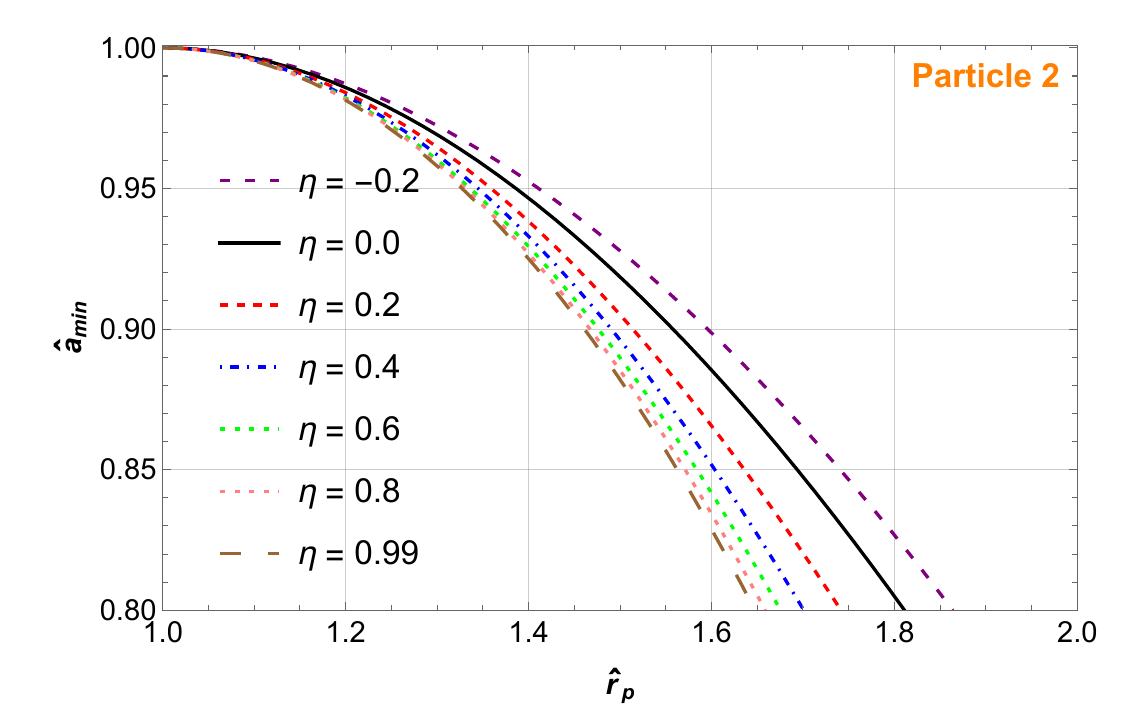}
    \caption{The plot shows the dependence of the values of the minimum spin lower limits of particles 0 and 2 on the decay radius $\hat{r}_p$ for the different values of the $\eta$ parameter in the left and right panels, respectively.}
    \label{fig:a1}
\end{figure*}
\begin{figure*}
    \includegraphics[scale=0.3]{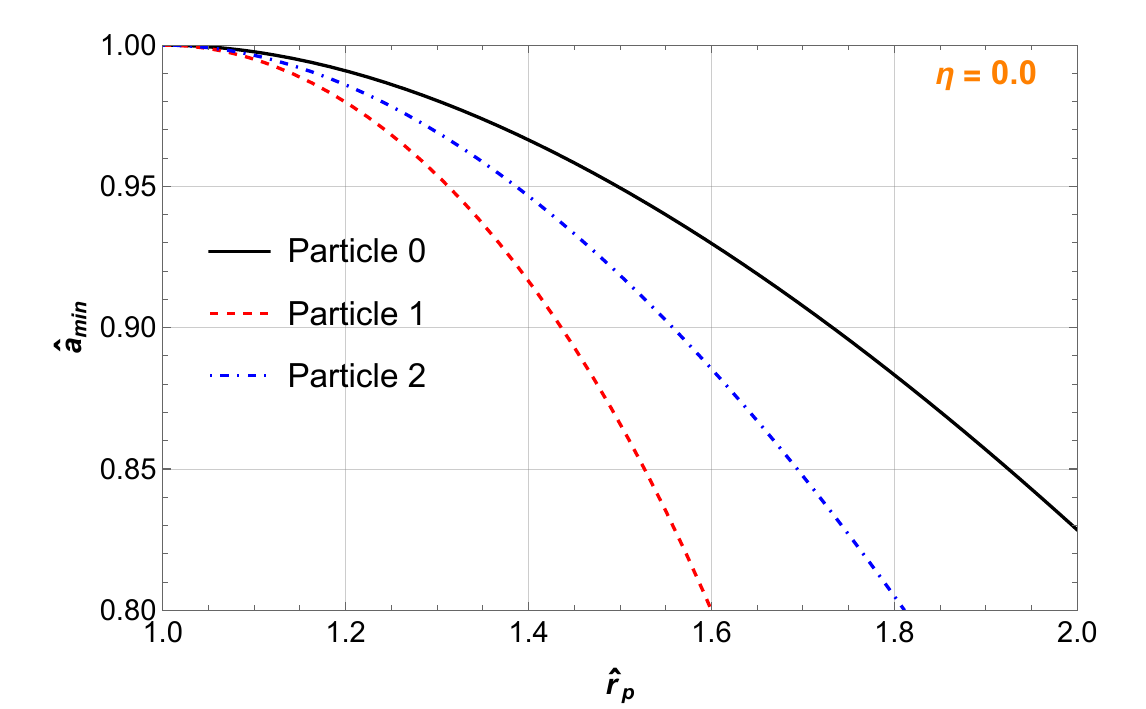}
    \includegraphics[scale=0.3]{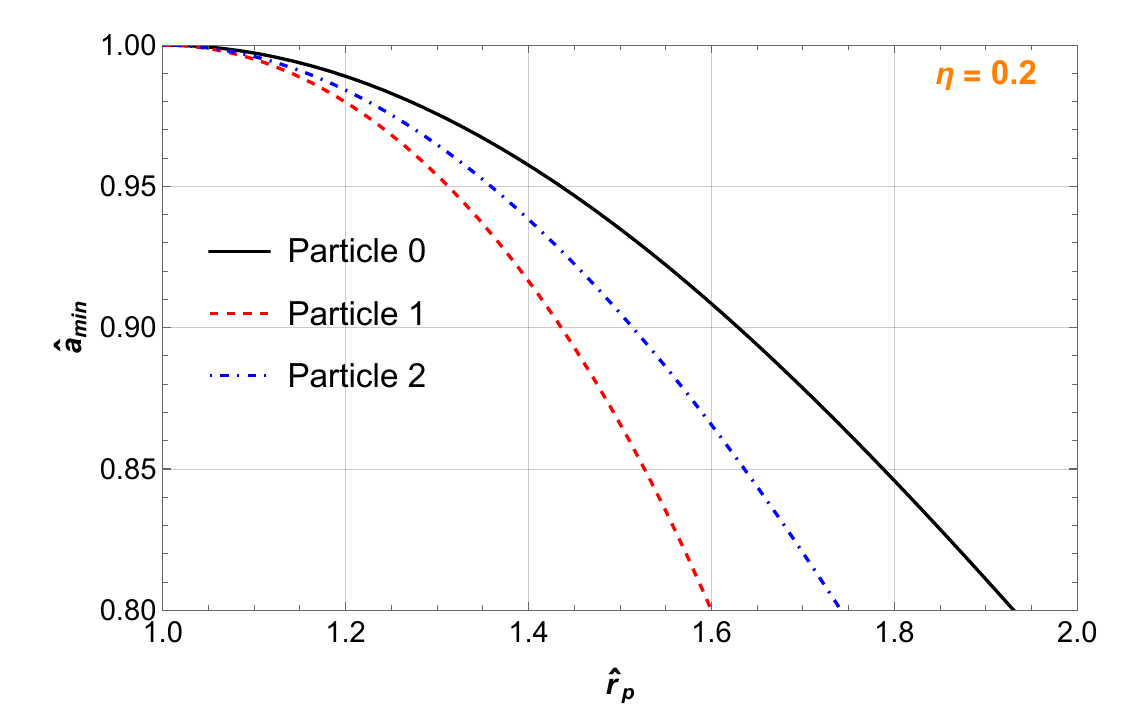}
    \includegraphics[scale=0.3]{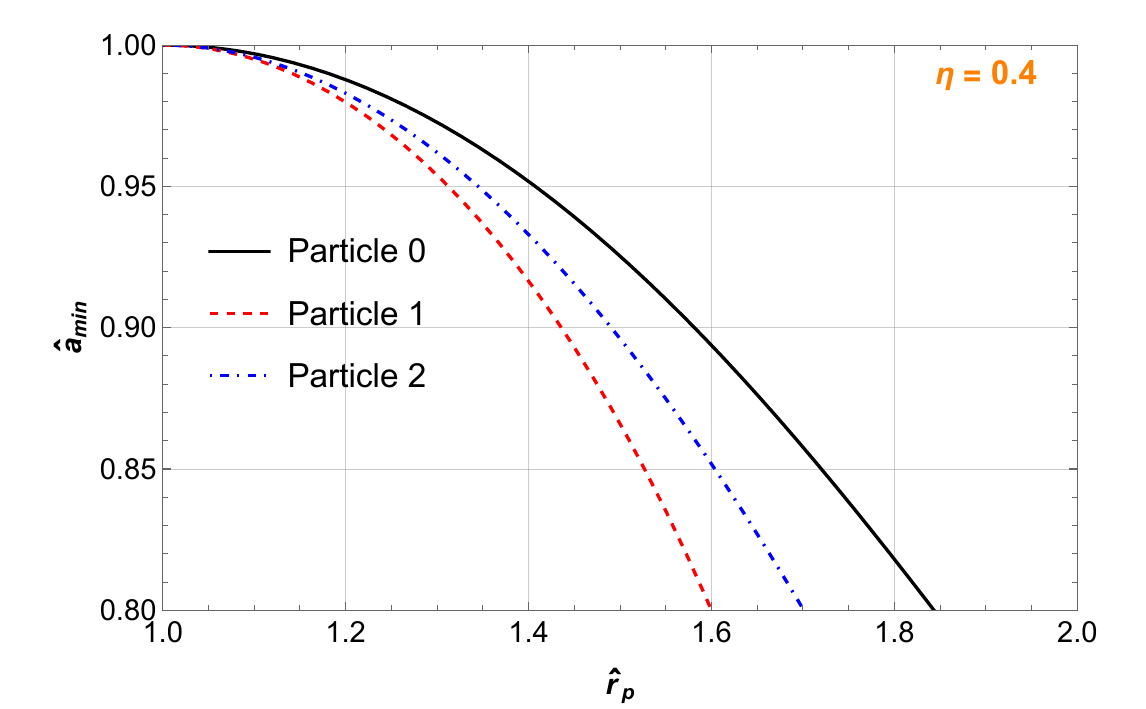}
    \caption{The plot illustrates a comparison in the values of the minimum spin threshold for three particles, while the $\eta$ parameter is kept constant.}
    \label{fig:a2}
\end{figure*}

This section is devoted to the iterative stopping conditions for the repetitive Penrose process. The following conditions must be satisfied at each step for the process to remain physically viable~\cite{Alloqulov:2026cyb}:
\begin{enumerate}
    \item[a)]  The mass deficit must satisfy $\mu_0-\mu_1-\mu_2>0$, a condition arising from nonlinear general relativistic processes. Dividing this inequality by $\mu_0$ gives $1-\Tilde{\mu}_1-\Tilde{\mu}_2>0$. 

    \item[b)] Throughout the iterative procedure, $\hat{E}_1$ must be negative, i.e., $\hat{E}_1<0$. A positive $\hat{E}_1$ would mean that the BH gains energy from particle 1 rather than losing rotational energy, and particle 2 would not have enough energy to escape. If $\hat{E}_1$ approaches zero, energy extraction terminates at that cycle. 

    \item[c)] The irreducible mass can not diminish across iterations. This condition follows directly from Hawking's area law~\cite{PhysRevLett.26.1344}, which states that the event horizon area of a BH never decreases. Since the irreducible mass $M_{irr}$ is proportional to the square root of the horizon area, see Eq.~(\ref{irreducible}), any energy extraction process must leave $M_{irr}$ non-decreasing.

    \item[d)] For every iteration, $E_{extractable,n}$ must be positive $\hat{E}_{extractable,n}>0$. This condition requires each individual cycle to produce a net positive amount of harvestable energy. As the BH spins down, the extractable energy per iteration decreases monotonically and reaches zero at the irreducible mass limit. 

    \item[e)] Turning points of particles 0 and 2 must be to the right of the effective potential maximum, while that of particle 1 must be to the left. Under this condition, particles 0 and 2 can come in from and return to infinity, while particle 1 is necessarily captured by the BH.  
\end{enumerate}
$\hat{E}_i=\hat{V}_{eff}^+$ condition places the particles at their turning points; it does not, by itself, satisfy the last condition. Therefore, we must impose that the classical turning point of each particle coincides with the maximum of its effective potential, i.e.,
\begin{equation}
\hat{V}_{eff,i}^+(\hat{r}_p)=\hat{E}_i\,, \quad \frac{d\hat{V}_{eff,i}^+}{d\hat{r}}\Big|_{\hat{r}=\hat{r}_p}=0\,,
\end{equation}
where $\hat{r}_p$ refers to the dimensionless decay radius $\hat{r}_p=r_p/M$. 
The lower spin bound $\hat{a}_{\min}$ in the repetitive Penrose process is, for each particle, the minimum dimensionless spin parameter allowing that particle to satisfy a permissible trajectory under the energy extraction conditions. If BH spin becomes lower than this threshold for any particle, the iterative extraction procedure cannot continue. In what follows, we discuss $\hat{a}_{\min}$ for each particle in detail via the corresponding equations. For $\hat{E}_0=1$, the termination condition at this stage is governed by particle 0, which determines the minimum permissible spin. This threshold is set by the co-rotating marginally bound orbit (MBO) of that particle. Since spacetime is independent of the coordinates $t$ and $\phi$, two constants of motion, which are specific energy and the axial component of the specific angular momentum, are admitted, where specific means per unit mass. One can define the specific energy from the normalization condition $g_{\mu\nu}\dot{x}^{\mu}\dot{x}^{\nu}=-1$ and $\dot{r}=\dot{\theta}=0$ as: $\hat{\mathcal{E}}=-(g_{tt}+\Omega g_{t\phi})\dot{t}$. It can be written as follows~\cite{2018igrc.book.....B, Hartle_2021}
\begin{equation}\label{energy}
\hat{{\cal{E}}}=-\frac{g_{tt}+\Omega g_{t\phi}}{\sqrt{-g_{tt}-2g_{t\phi}\Omega-g_{\phi\phi}\Omega^2}}\,,
\end{equation}
where
\begin{equation}
\Omega=\frac{-g_{t\phi,r}+\sqrt{\{-g_{t\phi,r}\}^2-\{g_{\phi\phi,r}\}\{g_{tt,r}\}}}{g_{\phi\phi,r}}\,,
\end{equation}
is the angular velocity of a particle following the co-rotating Keplerian orbit around the BH. For the rotating Ho\v{r}ava BH, it takes the following form
\begin{widetext}
\begin{eqnarray}
\Omega=\frac{1}{a^2M-r^3}\times\Big\{a (\eta +1) M-\frac{\sqrt{M} r \sqrt{2 \eta  M \left(a^3+3 a r^2\right)^2+r \left(a^2 (2 M+r)+r^3\right)^2+a^2 \eta ^2 M \left(a^2+3 r^2\right)^2}}{a^2 (2 M+r)+r^3}\Big\}
\end{eqnarray}
\end{widetext}
By solving the $\hat{\mathcal{E}}=1$ equation, one can find the minimum spin lower limit for particle 0. When $\hat{E}_0>1$, this bound is governed by particle 2 and lies at the co-rotating photon sphere radius. In the Appendix~\ref{a}, we provide a detailed derivation of the master equation for the prograde photon orbits around the rotating Ho\v{r}ava BH. The minimum spin lower limit can be found by solving Eq.~(\ref{eq5}). Lastly, the minimum lower limit of spin for particle 1 can be obtained by using the critical case $\hat{r}_p=\hat{r}_+$. Note that the event horizon radius of this spacetime does not depend on the $\eta$ parameter, as mentioned in the previous part. Therefore, in Fig.~\ref{fig:a1}, we plot the minimum spin lower limit of particles 0 and 2 as a function of the decay radius $\hat{r}_p$ for the different values of the $\eta$ parameter. It can be seen from this figure that the values of the minimum spin for both particles decrease under the influence of the $\eta$ parameter. To provide more information, we compare the minimum spin lower limits of three particles for fixed values of the $\eta$ parameter in Fig.~\ref{fig:a2}. One can observe from this figure that the following condition is fulfilled for the values of $\hat{a}_{\min}$
\begin{equation}
    \hat{a}_{\min,1}<\hat{a}_{\min,2}<\hat{a}_{\min,0}\,.
\end{equation}
In other words, the termination of the iteration is controlled by the spin lower bound set by particle 0.

\section{Numerical results}\label{sec:numerical}
 \begin{table*}[t]
    \centering
   \resizebox{1.0\textwidth}{!}{%
    \begin{tabular}{ccccccccccccccc}
    \hline
    \hline
    $n$ & $\frac{M_n}{M_0}$ & $\hat{a}_n$  & $\frac{\mu_{1,n}}{\mu_0}$ & $\frac{E_{1,n}}{\mu_0}$ & $\frac{E_{extractable,n}}{M_0}$ & $\frac{E_{extracted,n}}{M_0}$ & $\frac{M_{irr,n}}{M_0}$ & $\xi_n$ & $\Xi_n$ & $\hat{a}_{min,0,n}$\\
    \hline
0 & 1.000000 & 1.000000  & 0.0186394 & -0.0611251 & \(1 - \frac{1}{\sqrt{2}}\) & 0 & \(\frac{1}{\sqrt{2}}\) & -- & -- & 0.981346 \\
1 & 0.999389 & 0.997597  & 0.018532 & -0.0612095 & 0.268643 & 0.00061125 & 0.730746 & 0.0611251 & 0.0252057 & 0.981346 \\
2 & 0.998777 & 0.995212  & 0.0184244 & -0.0612936 & 0.258825 & 0.00122335 & 0.739952 & 0.0611673 & 0.0359085 & 0.981346 \\
3 & 0.998164 & 0.992845  & 0.0183167 & -0.0613772 & 0.251403 & 0.00183628 & 0.746761 & 0.0612094 & 0.0442584 & 0.981346 \\
4 & 0.997550 & 0.990497  & 0.0182088 & -0.0614604 & 0.245230 & 0.00245005 & 0.752320 & 0.0612513 & 0.0514036 & 0.981346 \\
5 & 0.996935 & 0.988166  & 0.0181007 & -0.0615432 & 0.239860 & 0.00306466 & 0.757076 & 0.0612932 & 0.0577873 & 0.981346 \\
6 & 0.996320 & 0.985855  & 0.0179925 & -0.0616256 & 0.235063 & 0.00368009 & 0.761257 & 0.0613348 & 0.0636362 & 0.981346 \\
7 & 0.995704 & 0.983562  & 0.0178839 & -0.0617075 & 0.230703 & 0.00429635 & 0.765000 & 0.0613764 & 0.0690844 & 0.981346 \\
 \hline
 \hline
    \end{tabular}
    }
    \caption{The table demonstrates the changes in the BH parameters and quantities of the repetitive Penrose across the iterations. Here, we set $\eta=-0.2$ and $\hat{r}_p=1.4$.}
    \label{tab1}
\end{table*}
\begin{table*}[t]
    \centering
   \resizebox{1.0\textwidth}{!}{%
    \begin{tabular}{ccccccccccccccc}
    \hline
    \hline
    $n$ & $\frac{M_n}{M_0}$ & $\hat{a}_n$ & $\frac{\mu_{1,n}}{\mu_0}$ & $\frac{E_{1,n}}{\mu_0}$ & $\frac{E_{extractable,n}}{M_0}$ & $\frac{E_{extracted,n}}{M_0}$ & $\frac{M_{irr,n}}{M_0}$ & $\xi_n$ & $\Xi_n$ & $\hat{a}_{min,0,n}$\\
    \hline
0 & 1.000000 & 1.000000  & 0.0198720 & \(-0.0318100\) & \(1 - \frac{1}{\sqrt{2}}\) & 0 & \(\frac{1}{\sqrt{2}}\) & -- & -- & 0.962404 \\
1 & 0.999682 & 0.996772  & 0.0197633 & \(-0.0319090\) & 0.264973 & 0.00031810 & 0.734709 & 0.0318100 & 0.0113930 & 0.962404 \\
2 & 0.999363 & 0.993564  & 0.0196550 & \(-0.0320076\) & 0.253759 & 0.00063719 & 0.745604 & 0.0318595 & 0.0162820 & 0.962404 \\
3 & 0.999043 & 0.990376  & 0.0195469 & \(-0.0321058\) & 0.245311 & 0.00095727 & 0.753731 & 0.0319089 & 0.0201183 & 0.962404 \\
4 & 0.998722 & 0.987208  & 0.0194391 & \(-0.0322036\) & 0.238303 & 0.00127832 & 0.760419 & 0.0319581 & 0.0234168 & 0.962404 \\
5 & 0.998400 & 0.98406  & 0.0193316 & \(-0.0323011\) & 0.232218 & 0.00160036 & 0.766182 & 0.0320072 & 0.0263759 & 0.962404 \\
6 & 0.998077 & 0.980932  & 0.0192243 & \(-0.0323981\) & 0.226792 & 0.00192337 & 0.771285 & 0.0320562 & 0.0290972 & 0.962404 \\
7 & 0.997753 & 0.977823  & 0.0191173 & \(-0.0324948\) & 0.221866 & 0.00224735 & 0.775887 & 0.0321050 & 0.0316406 & 0.962404 \\
8 & 0.997428 & 0.974735  & 0.0190106 & \(-0.0325911\) & 0.217338 & 0.00257230 & 0.780090 & 0.0321537 & 0.0340452 & 0.962404 \\
9 & 0.997102 & 0.971665  & 0.0189042 & \(-0.0326869\) & 0.213136 & 0.00289821 & 0.783966 & 0.0322023 & 0.0363380 & 0.962404 \\
10 & 0.996775 & 0.968616  & 0.0187980 & \(-0.0327824\) & 0.209208 & 0.00322508 & 0.787566 & 0.0322508 & 0.0385384 & 0.962404 \\
11 & 0.996447 & 0.965586  & 0.0186920 & \(-0.0328775\) & 0.205515 & 0.00355290 & 0.790932 & 0.0322991 & 0.0406613 & 0.962404 \\
12 & 0.996118 & 0.962575  & 0.0185863 & \(-0.0329721\) & 0.202026 & 0.00388168 & 0.794092 & 0.0323473 & 0.0427181 & 0.962404 \\
 \hline
 \hline
    \end{tabular}
    }
    \caption{The table shows the values of the identical quantities as in Table~\ref{tab1} for $\hat{r}_p=1.6$.}
    \label{tab2}
\end{table*}

\begin{figure*}[htbp]
    \includegraphics[scale=0.3]{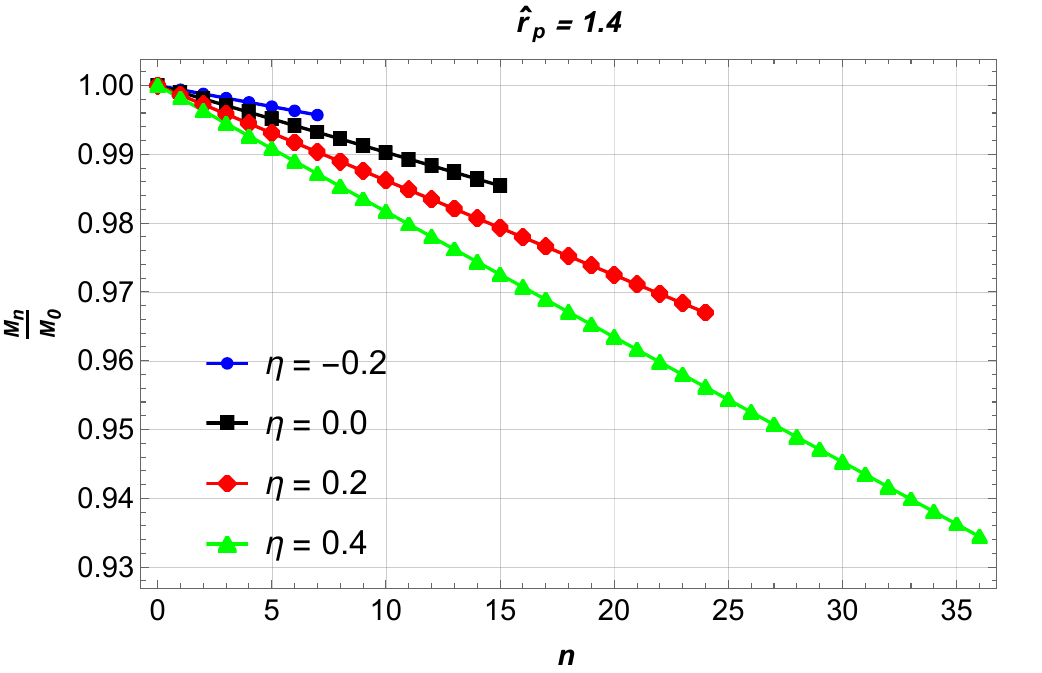}
    \includegraphics[scale=0.3]{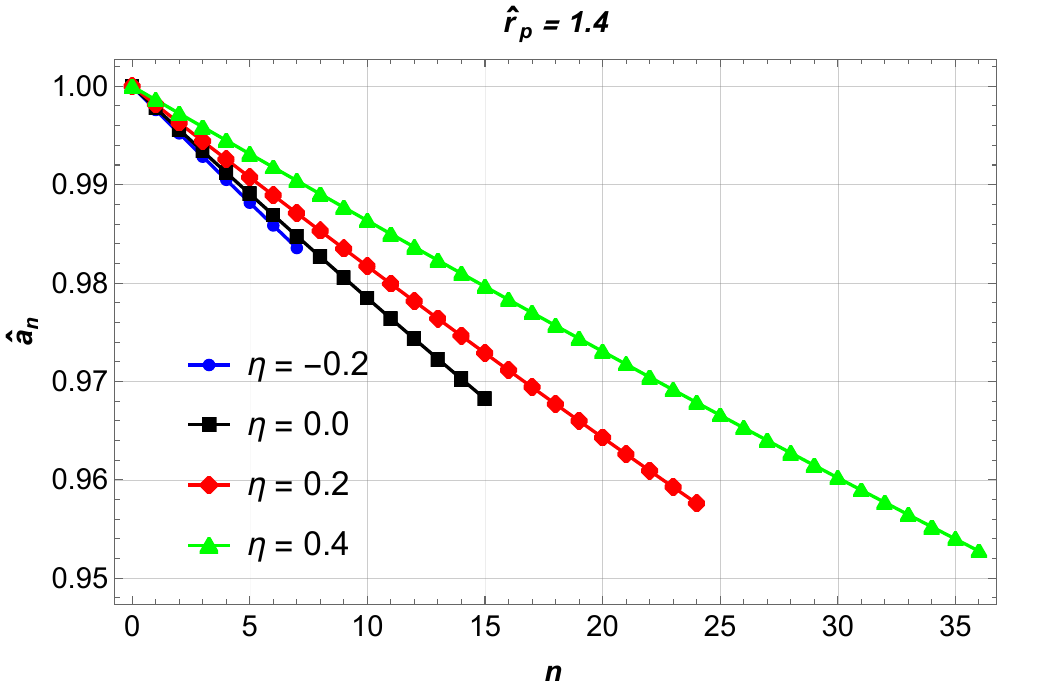}
    \includegraphics[scale=0.3]{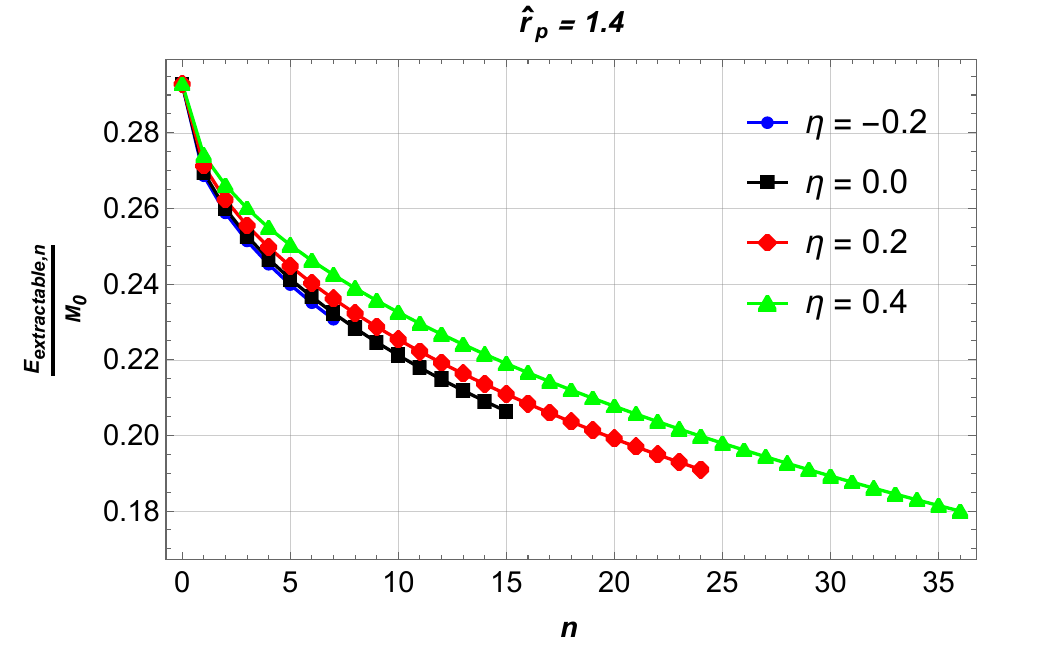}
    \includegraphics[scale=0.3]{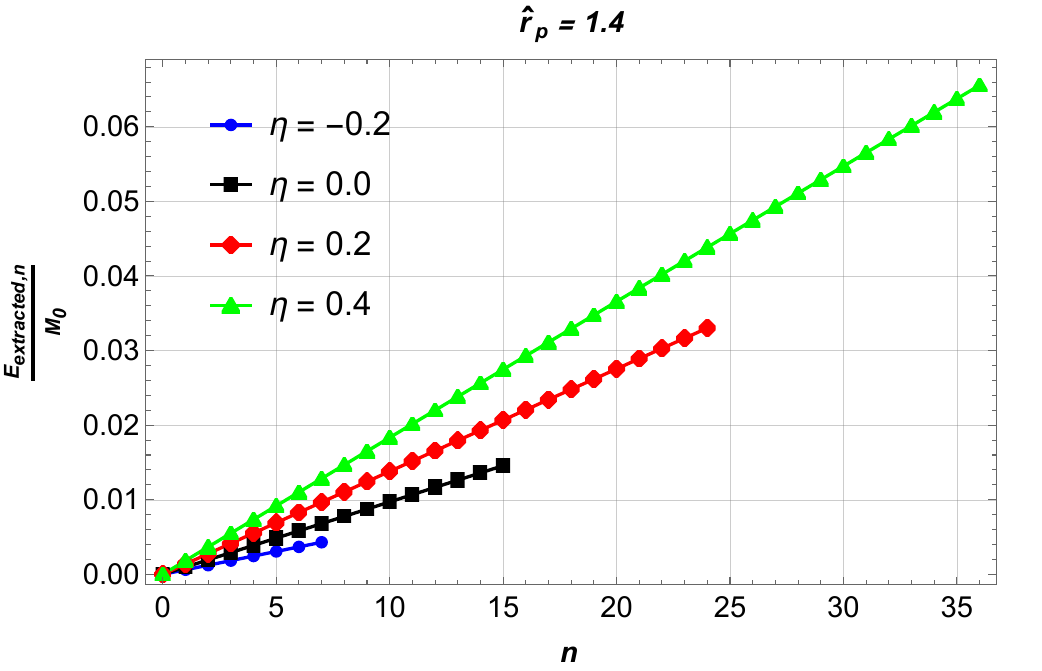}
    \includegraphics[scale=0.3]{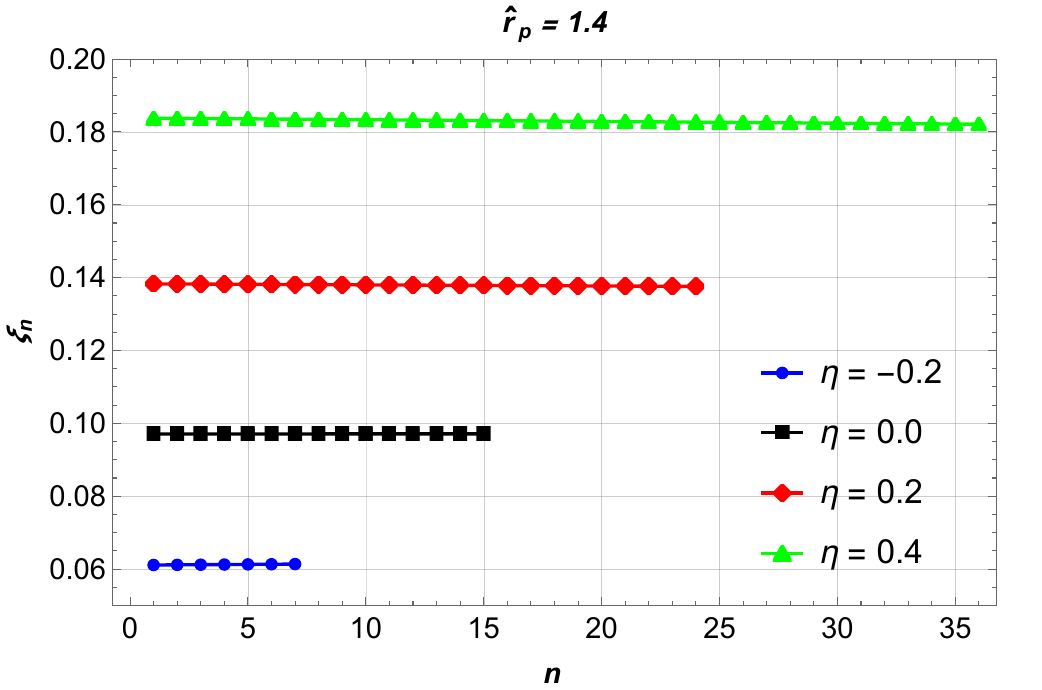}
    \includegraphics[scale=0.3]{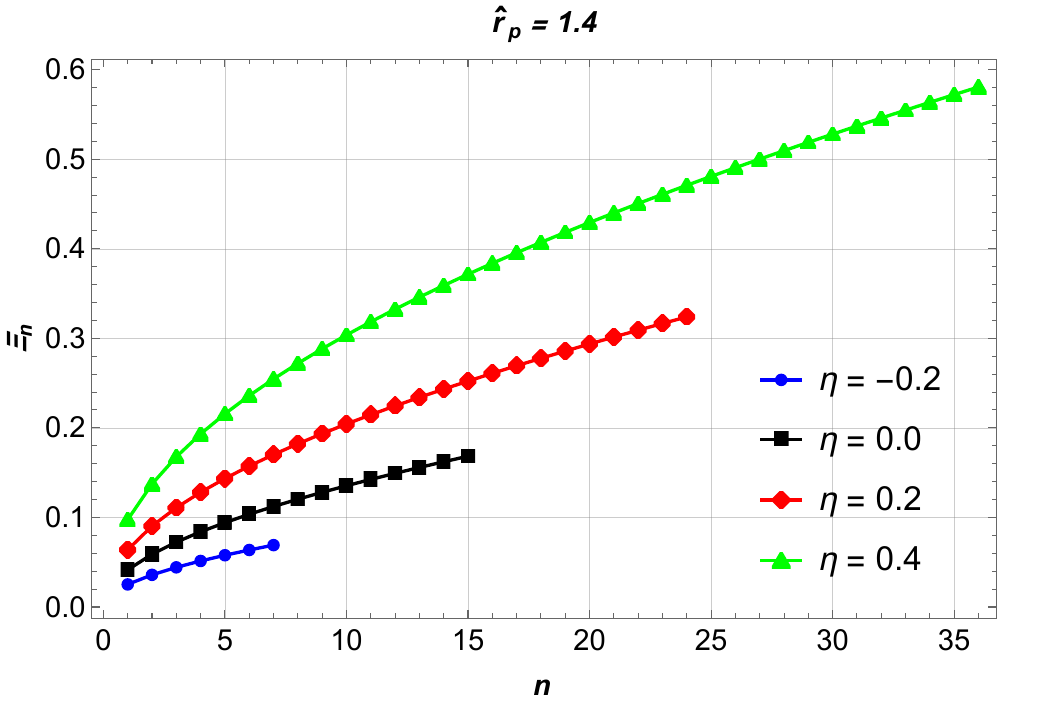}
    \caption{The evolution of the rotating Ho\v{r}ava BH parameters and energy extraction quantities during the repetitive Penrose process for a dimensionless particle splitting radius $\hat{r}_p=1.4$, considering different values of the $\eta$ parameter. The panels show the variation of the BH mass, dimensionless spin, remaining extractable energy, cumulative extracted energy, EROI $\xi_n$ and EUE $\Xi_n$ with the iteration number $n$.}
    \label{first}
\end{figure*}
In this part, we provide numerical results for the energy extraction from the rotating Ho\v{r}ava BH via the repetitive Penrose process. The numerical computation is performed through an iterative procedure. We begin by setting the initial BH and particle parameters, then evaluate the unknown quantities and update the BH parameters via Eqs.~(\ref{iter1}) and (\ref{iter2}). At the end of each iteration, we check all conditions: if one of the conditions is not fulfilled, the process stops; otherwise, it continues to the next iteration with the updated BH parameters. For these calculations, we adopt $\hat{E}_0=1$ to maximize the EROI~\cite{Wang:2025nfv,Zhang2024, Alloqulov:2026cyb}. We further adopt parameter values, which are chosen carefully so that all required conditions are satisfied, similar to those in Ref.~\cite{Ruffini:2024dwq}, namely $\hat{p}_{\phi,1}=-19.434$, $\nu=\mu_2/\mu_1=0.78345$ and $\mu_0=10^{-2}M$. These identical selected values of the parameter permit a direct comparison between Kerr and rotating Ho\v{r}ava BHs. 
\begin{figure*}[htbp]
    \includegraphics[scale=0.3]{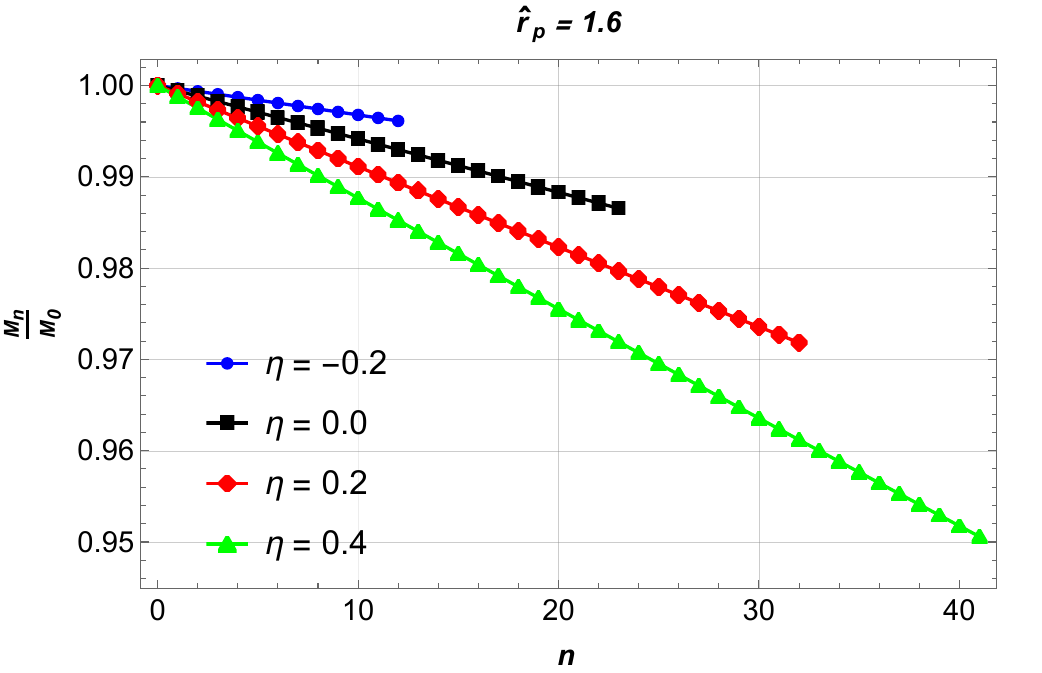}
    \includegraphics[scale=0.3]{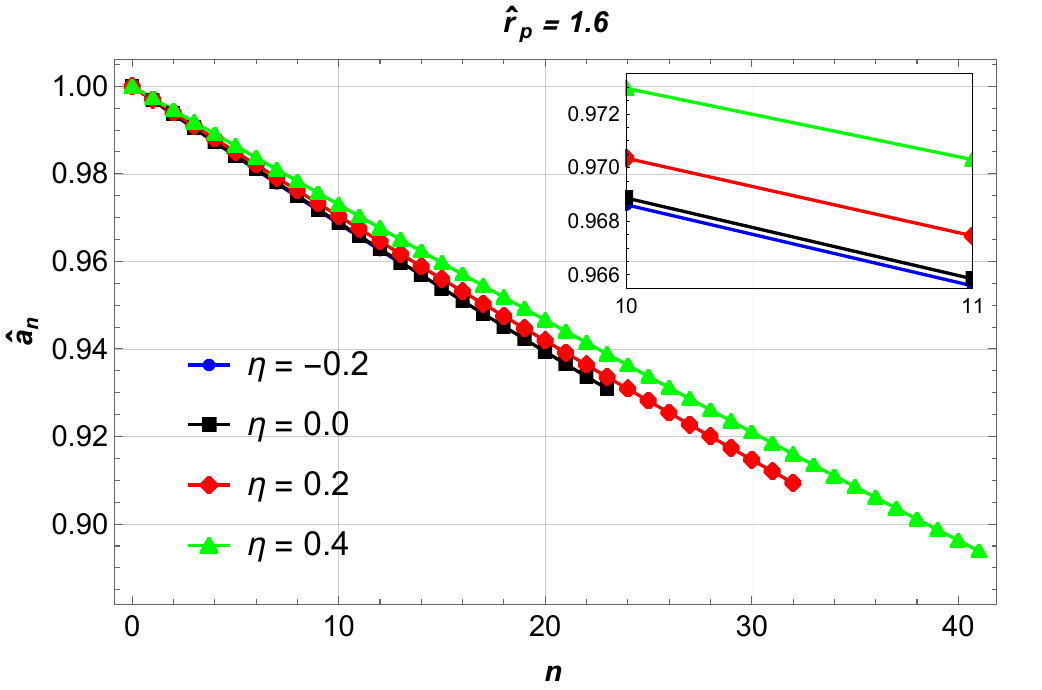}
    \includegraphics[scale=0.3]{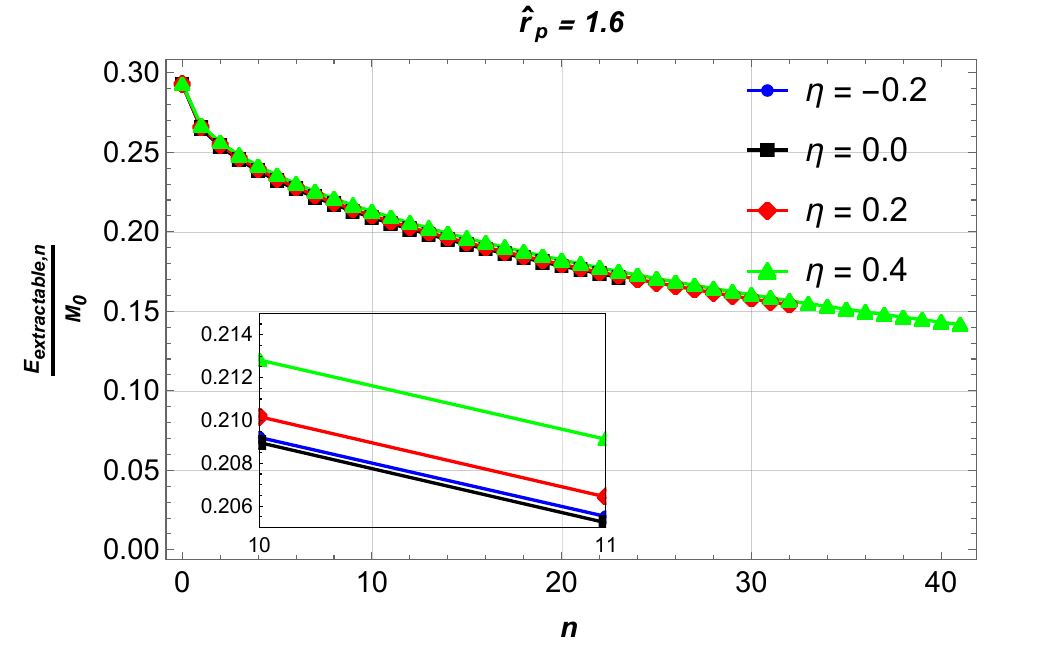}
    \includegraphics[scale=0.3]{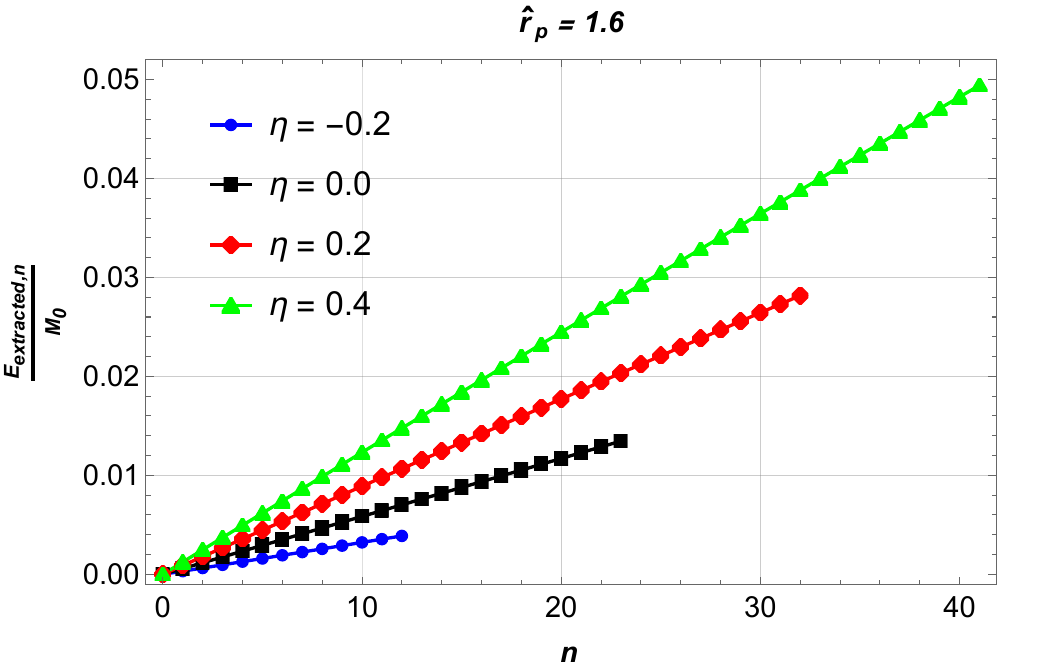}
    \includegraphics[scale=0.3]{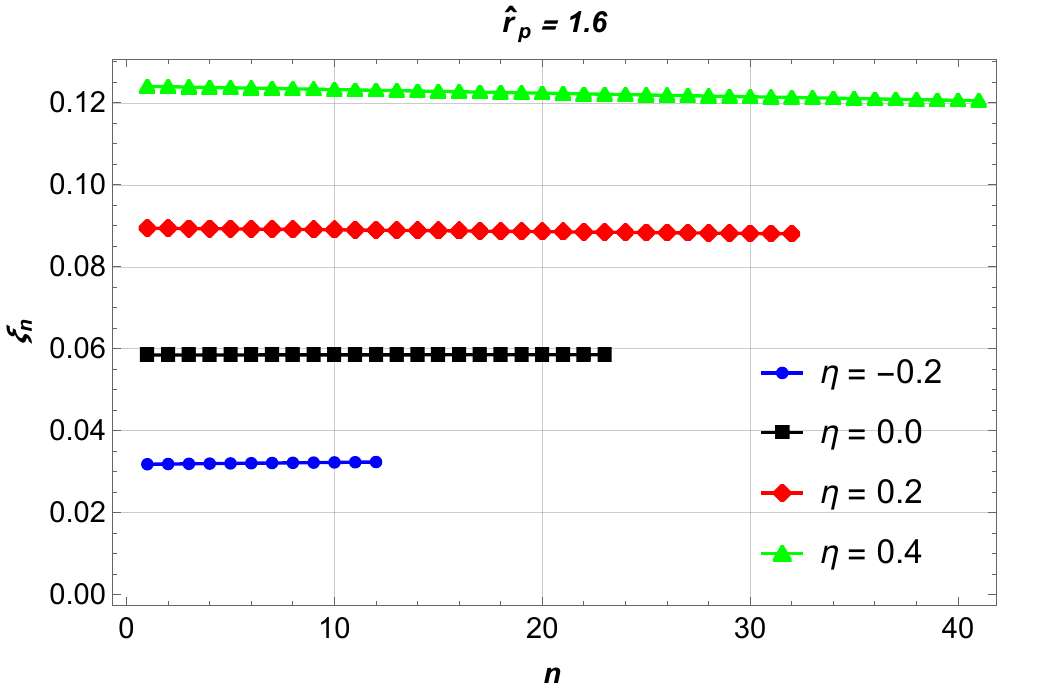}
    \includegraphics[scale=0.3]{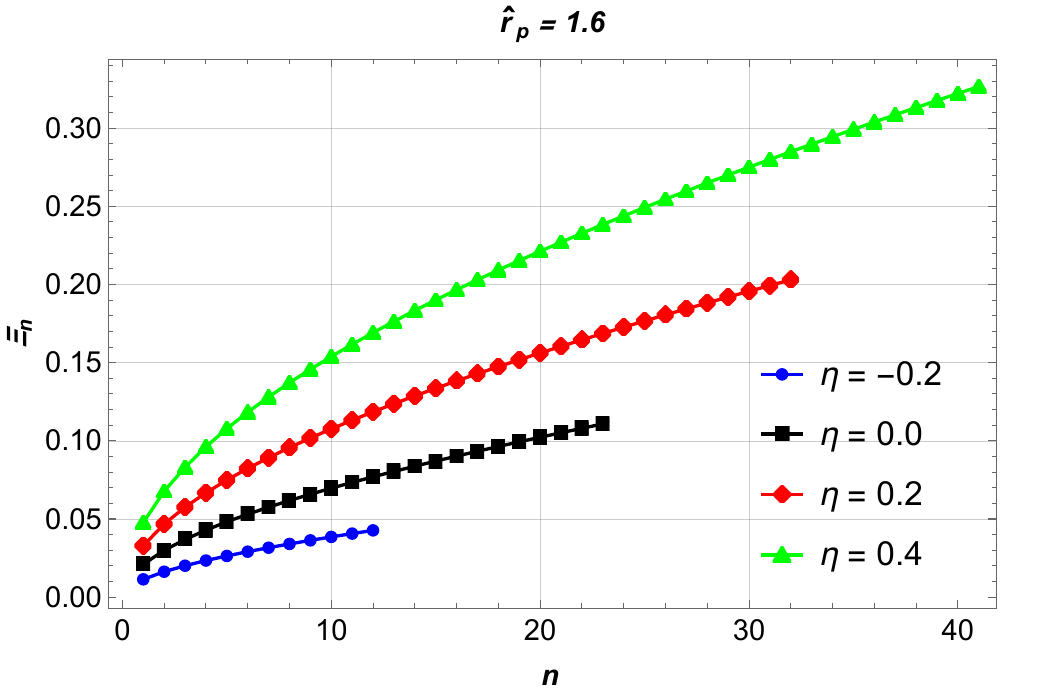}
    \caption{The figure presents the evolution of the same quantities as in Fig.~\ref{first}, but for a dimensionless particle splitting radius of $\hat{r}_p=1.6$.}
    \label{second}
\end{figure*}
Firstly, we choose the decay radius and Lorentz-violating parameter as $\hat{r}_p=1.4$ and $\eta=-0.2$. After the corresponding calculations, we tabulated the numerical results for BH parameters and associated quantities of the repetitive Penrose process in Table~\ref{tab1}. As mentioned before, the spin lower limit is controlled by the particle 0. Therefore, we put the values of $\hat{a}_{\min,0}$ in the last column of this table. It is worth noting that the values of the $\eta$ parameter do not change during the iteration because it is a dimensionless parameter. As an outcome, the dimensionless spin lower limit of the particle 0 also does not change for the fixed $\hat{r}_p$. The last column displays a constant value of $\hat{a}_{\min,0}$ to facilitate direct comparison with the updated BH spin values. One can see from this table that the iteration stopped at $n=7$, since from the next iteration onward, $\hat{a}_{\min,0}$ exceeds $\hat{a}$. Table~\ref{tab1} also shows that part of the decrease in extractable energy appears as extracted energy, while the rest goes toward increasing the irreducible mass. According to the EUE, 6.9 \% of the decrease in extractable energy is converted into extracted energy. 

Moreover, we perform the same calculations for the repetitive Penrose process only by changing the decay radius to $\hat{r}_p=1.6$. The corresponding results are presented in  Table~\ref{tab2}. One can easily see that the iteration procedure stopped at $n=12$ for this case. The results show that reducing the spin of the rotating Ho\v{r}ava BH prevents the complete extraction of its rotational energy, owing to the nonlinear increase of the irreducible mass. After the repetitive Penrose process terminates, the remaining extractable energy is $0.230703 M$ for $\hat{r}_p=1.4$ and $0.202026 M$ for $\hat{r}_p=1.6$, implying that a substantial amount of energy could still be extracted via other energy extraction mechanisms. 
Actually, it is hard to assess this mechanism from results only for the $\eta=-0.2$ case. Therefore, we carry out the same numerical calculations for other values of the Lorentz-violating parameter $\eta$. The corresponding results for $\hat{r}_p=1.4$ and $\hat{r}_p=1.6$ are demonstrated in Figs.~\ref{first} and~\ref{second}, respectively. Particularly, these figures illustrate the evolution of BH parameters and energy extraction characteristics during the repetitive Penrose process. In both cases, successive extraction events lead to a gradual decrease in the BH mass and dimensionless spin, accompanied by a reduction in the remaining extractable energy and an increase in the cumulative extracted energy. The dependence of these quantities on the $\eta$ parameter highlights the influence of the spacetime geometry on the energetics of the process. In particular, the results indicate that increasing $\eta$ enhances the cumulative energy extraction, EROI and EUE within the considered parameter range. However, the extraction process does not continue until the entire rotational energy reservoir is exhausted, as mentioned before. Instead, it terminates when the evolving BH spin falls below the minimum threshold required to maintain physically admissible trajectories for the incoming particle. A comparison of the two splitting radii further reveals that the location of particle decay affects the evolution and termination of the energy extraction process, as well as the resulting energy extraction efficiency.

\section{Conclusions}\label{summary}

Investigating energy extraction from rotating BHs provides an opportunity to explore the properties of spacetime geometry and assess the impact of deviations from GR on astrophysical processes. The repetitive Penrose process represents a particularly interesting mechanism in this context, as successive particle decays may extract a substantial fraction of the rotational energy available in a BH. 

In the present work, we considered the repetitive Penrose process in the spacetime of a rotating Ho\v{r}ava BH, where deviations from the Kerr geometry are characterized by the Lorentz-violating parameter $\eta$. We examined how this parameter modifies the ergoregion and affects the conditions required for successive energy extraction. Our analysis demonstrates that, although the event horizon and irreducible mass retain their Kerr-like characteristics, the modified ergoregion influences the energetics of the extraction process. We further establish the conditions required for successive extraction cycles, including the mass-deficit condition, negative energy of the captured fragment, nondecreasing irreducible mass, positive net extractable energy, and the appropriate arrangement of particle turning points relative to the effective potential maximum. Particularly, after analyzing the spin lower limits for three particles, we found that the minimum spin threshold is governed by the incoming particle, while its values depend on both particle splitting radius and the $\eta$ parameter. 

Subsequently, we perform numerical calculations by setting the BH spin to $\hat{a}=1$, since the extractable energy reaches its maximum in this case. Our results indicate that the BH mass and dimensionless spin decrease progressively during the extraction process, while the cumulative extracted energy, EROI and EUE increase. The magnitude of these changes depends on the $\eta$ parameter and the particle splitting radius. For the investigated configurations, larger values of the $\eta$ parameter lead to enhanced cumulative energy extraction and improved energetic performance. Nevertheless, the process does not exhaust the entire rotational energy reservoir. Instead, it terminates when the evolving BH spin becomes insufficient to sustain the required particle trajectory, with the increase in irreducible mass further limiting the available extractable energy. 

Although the present analysis is based on an idealized particle decay framework, it illustrates how modifications of gravitational geometry may affect the energy extraction process. Further investigations incorporating more general particle trajectories, realistic astrophysical environments and alternative rotating BH solutions would be valuable for establishing the broader implications of the repetitive Penrose process in theories beyond GR.

\section*{ACKNOWLEDGEMENT}

This research was funded by the National Natural Science Foundation of China (NSFC) under Grant No. U2541210.

\appendix

\section{Calculation of the master equation for circular photon sphere around the rotating Ho\v{r}ava BH.}\label{a}

In this part, we provide calculations of the master equation governing the circular photon sphere orbits around the rotating Ho\v{r}ava BH. Since the spacetime is stationary and axisymmetric, the energy $\mathcal{E}$ and axial angular momentum $\mathcal{L}_z$ are conserved along photon trajectories. For null geodesics, the normalization condition is $g_{\mu\nu}\dot{x}^{\mu}\dot{x}^{\nu}=0$, where an overdot denotes differentiation with respect to an affine parameter. One can write the conserved quantities as~\cite{Hartle_2021, 2018igrc.book.....B}
\begin{align}
    \mathcal{E}=-(g_{tt}\dot{t}+g_{t\phi}\dot{\phi})\,, \quad \mathcal{L}_z=g_{t\phi} \dot{t}+g_{\phi\phi} \dot{\phi}\,.
\end{align}
Using the geodesic equation for the radial motion, we can find $\dot{r}^2=V_{eff}$, where the effective potential can be written as:
\begin{equation}
V_{eff}=\frac{\mathcal{E}^2g_{\phi\phi}+2\mathcal{E}\mathcal{L}_zg_{t\phi}+\mathcal{L}_z^2g_{tt}}{g_{tt}g_{\phi\phi}-g^2_{t\phi}}\,.
\end{equation}
It is worth noting that the effective potential and its first derivative must vanish for the circular photon orbit. Therefore, one can find the following expressions 
\begin{eqnarray}
 && g_{\phi\phi}+2bg_{t\phi}+b^2g_{tt}=0\,,\nonumber \\
 && g'_{\phi\phi}+2bg'_{t\phi}+b^2g'_{tt}=0
\end{eqnarray}
where $b=\mathcal{L}_z/\mathcal{E}$ is the impact parameter. After evaluating the above equations, one can find the impact parameter in terms of the metric tensors and their derivatives as
\begin{equation}
  2b=\frac{g'_{\phi\phi}g_{tt}-g_{\phi\phi}g'_{tt}}{g_{t\phi}g'_{tt}-g'_{t\phi}g_{tt}}  
\end{equation}
After simple algebra, we can find the following master equation for the circular photon sphere around the rotating Ho\v{r}ava BH
\begin{eqnarray}\label{eq5}
&& 4a^2M^2\eta(\eta+2) A \Delta-r[r^3+a^2r+2a^2M]^2\times \nonumber \\
&& \times [r(r-3M)^2-4a^2M]=0\,,
\end{eqnarray}
where
\begin{align}
  \Delta=r^2-2Mr+a^2\,, \quad A=(a^2+3r^2)^2  \,.
\end{align}
Eq.~(\ref{eq5}) serves as a master equation to find prograde photon orbits around the rotating Ho\v{r}ava BH.

\bibliographystyle{apsrev4-1}  

\bibliography{ref}
\end{document}